\documentclass[aps,pra,twocolumn,superscriptaddress,floatfix,nofootinbib,longbibliography]{revtex4-2}
\usepackage{amsmath,amssymb,bm}
\usepackage{dsfont}
\usepackage{braket}
\usepackage{graphicx}
\usepackage{xcolor}
\usepackage[colorlinks=true,allcolors=blue]{hyperref}

\newcommand{\dd}{\mathrm{d}}
\newcommand{\JTA}{\mathrm{JTA}}

\renewcommand{\Re}{\operatorname{\mathfrak{Re}}}
\renewcommand{\Im}{\operatorname{\mathfrak{Im}}}
\newcommand{\D}{\hat{D}}
\newcommand{\Dfreq}{\hat{\mathcal{D}}}
\newcommand{\SC}{\mathcal{S}_C}
\newcommand{\SE}{\mathcal{S}_{\mathcal{E}}}
\newcommand{\Fq}{\mathcal{F}}          % quantum Fisher information
\newcommand{\Fc}{F}                    % Fisher information of a given measurement
\newcommand{\Uc}{\mathcal{U}}          % mean Uhlmann curvature
\newcommand{\Var}{\operatorname{Var}}
\newcommand{\labelledgraphic}[3]{%
  \begin{minipage}[b]{#2}\raggedright{\small(#1)}\\[1pt]%
  \includegraphics[width=\linewidth]{#3}\end{minipage}}

\begin{document}

\title{Time scaling and delay estimation with Hong--Ou--Mandel interferometry using photon pairs and classical light}

\author{Marc Younes}
\affiliation{LTCI, T\'el\'ecom Paris, Institut Polytechnique de Paris,
19 Place Marguerite Perey, 91120 Palaiseau, France}
\author{Eloi Descamps}
\affiliation{LTCI, T\'el\'ecom Paris, Institut Polytechnique de Paris,
19 Place Marguerite Perey, 91120 Palaiseau, France}
\author{Nicolas Fabre}
\email{nicolas.fabre@telecom-paris.fr}
\affiliation{LTCI, T\'el\'ecom Paris, Institut Polytechnique de Paris,
19 Place Marguerite Perey, 91120 Palaiseau, France}

\date{\today}

\begin{abstract}
A generalized Hong--Ou--Mandel (HOM) interferometer, in which a time delay and a temporal
dilation act on the same photon, is investigated for the simultaneous estimation of these
two parameters, first with separable and spectrally entangled photon pairs, then with
classical fields, phase-stabilized or not. An interferometric result is established first:
for separable photon pairs and for classical fields, the coincidence probability samples the
scalogram of the input field, \textit{i.e.}, the squared modulus of its wavelet transform,
just as a delay combined with a frequency shift samples the spectrogram; for spectrally
entangled pairs, the coincidence probability is not a scalogram. This
interferometric picture is then complemented by a quantum metrological analysis, which
quantifies the precision with which the delay and the dilation can be jointly estimated.  For separable or entangled photon pairs
with a Gaussian joint spectral amplitude, the quantum Fisher information matrix of the
delay and the dilation factor is obtained in closed form. The delay sensitivity is set by
the bandwidth of the photons, while the dilation sensitivity is set by the central
frequency. Since translations and dilations do not commute, the two parameters are nearly
maximally incompatible for separable photons, and spectral entanglement reduces this
incompatibility. In the HOM interferometer, coincidence counting retrieves one half
of the quantum Fisher information for separable photons, within a narrow range of dilation
factors around unity, while entangled pairs reach at the dip up to twice this information
for the parameter favored by the spectral correlations. Classical fields reproduce part of
this behavior once the optical phase is stabilized. With a relative phase controlled and
randomly switched between two opposite values, classical fields also produce a vanishing
coincidence rate, and a dip deeper than 50\% is therefore not by itself a witness of
non-classicality; locked to a dark fringe, classical fields even reach at the dip the same information per photon as a separable
photon pair. Without phase stabilization, the usual operating condition of HOM
interferometry, the visibility of classical fields does not exceed 50\%, and photon pairs,
separable or entangled, outperform every classical state of light near the dip.
\end{abstract}

\maketitle

% =====================================================================
\section{Introduction}
\label{sec:intro}
% =====================================================================

Interferometry translates phase shifts induced by physical processes into measurable
intensity variations, while quantum metrology establishes the ultimate precision limits of
the resulting parameter estimation
schemes~\cite{giovannetti_advances_2011,degen_quantum_2017,polino_photonic_2020}.
Hong--Ou--Mandel (HOM) interference is a paradigmatic example~\cite{bouchard_two-photon_2021}:
two photons impinging on a balanced beam splitter produce a dip in the coincidence rate---or
a peak, for an antisymmetric joint spectral
amplitude~\cite{fedrizzi_anti-symmetrization_2009,francesconi_engineering_2020}---depending
on the overlap and exchange symmetry of their joint modal state. The original experiment
used this effect to measure sub-picosecond time intervals between two photons generated by a
nonlinear process~\cite{hong_measurement_1987}. HOM interferometry was later shown to cancel
group-velocity dispersion~\cite{steinberg_dispersion_1992} and, with respect to its
classical counterpart, to offer a twofold resolution enhancement and the cancellation of
even-order dispersion, the basis of quantum optical coherence
tomography~\cite{abouraddy_quantum_2002,nasr_demonstration_2003,okano_054_2015,yepiz-graciano_spectrally_2020}.
Estimation strategies based on the Fisher information have since pushed the precision to the
few-attosecond level~\cite{doi:10.1126/sciadv.aap9416,Chen_2019,scott_beyond_2020}. Such
nanometer-scale path resolution is attractive for quantum imaging
and sensing of photosensitive samples, which require a low photon
flux~\cite{taylor_quantum_2016,casacio_quantum-enhanced_2021}, including full-field HOM microscopy of transparent
samples~\cite{ndagano_quantum_2022} and HOM-based fluorescence-lifetime
sensing~\cite{lyons_fluorescence_2023}.

Beyond pure delays, generalized HOM interferometers have been used to measure the
chronocyclic Wigner distribution of photon pairs~\cite{douce_direct_2013}, to characterize
single photons spectrally~\cite{FabreSpectrogram} and to estimate time and frequency shifts
with separable or entangled photons~\cite{FabreFI,descamps_time-frequency_2023}
and, more generally, to observe the signature of logical operations in chronocyclic phase
space~\cite{fabre_time-frequency_2022,46qd-jc1v}. The timing
precision of two-photon interference and its degradation by imperfect visibility have been
analyzed theoretically and experimentally~\cite{jordan_quantum_2022,meskine_approaching_2024},
and frequency-resolved sampling reaches the quantum limit for a delay far beyond the photon
coherence time~\cite{triggiani_ultimate_2023}. These works belong to a broader effort,
spanning quantum optics and lidar, to determine the ultimate precision of joint time and
frequency (equivalently, range and velocity)
estimation~\cite{maccone_quantum_2020,reichert_quantum-enhanced_2022,reichert_resource-optimal_2026}. This effort is
closely related to quantum illumination, where entanglement between a probe and a retained
ancilla improves the detection of a target in a noisy, lossy
environment~\cite{lloyd_enhanced_2008,tan_quantum_2008,lopaeva_experimental_2013,zhang_entanglement-enhanced_2015,barzanjeh_microwave_2020}.
Entangled photon pairs likewise improve the simultaneous estimation of the range and radial
velocity of a target~\cite{zhuang_entanglement-enhanced_2017,liu_enhancing_2019}, with a
trade-off between the two precisions set by the bandwidth~\cite{huang_quantum-limited_2021}.
In most of these schemes, the influence of the motion of the target is modeled as a Doppler shift of the
carrier frequency of the probe. This description holds for narrowband signals, whose
envelope is negligibly dilated over the observation time: only the shift of the carrier
then matters. This narrowband description fails for broadband pulses, for which the Doppler effect acts as a
dilation of the time axis and the delay--Doppler ambiguity function becomes a wavelet
transform~\cite{kelly_matched-filter_1965,weiss_wavelets_1994}. Shifts and dilations are
both operations in the chronocyclic phase space of ultrashort pulses~\cite{Paye1992}, in
which time and frequency act as conjugate quantum continuous
variables~\cite{fabre_time-frequency_2022}, a description complementary to the
temporal-mode and frequency-bin encodings of quantum
information~\cite{brecht_photon_2015,raymer_temporal_2020,lukens_frequency-encoded_2017,kues_on-chip_2017,maltese_generation_2020,lu_frequency-bin_2023}.
Time shifts are produced by variable optical delays, and frequency shifts by nonlinear
frequency conversion~\cite{iaconis_spectral_1998} or by electro-optic phase modulation,
demonstrated at the single-photon level~\cite{wright_spectral_2017,Kurzyna:22}. Dilations
are produced by temporal imaging systems, built from time lenses, which follow from
space--time duality~\cite{kolner_space-time_1994,salem_application_2013} and have been
demonstrated with classical pulses~\cite{kolner_temporal_1989}. Time lenses acting on
quantum light have been analyzed and
demonstrated~\cite{Karpi_ski_2016,spectral_eng,Patera_2017,Patera_2023},
based on electro-optic phase modulation~\cite{sosnicki_interface_2023}, four-wave
mixing~\cite{joshi_picosecond-resolution_2022} or quantum
memories~\cite{mazelanik_optical-domain_2022}.

The present work replaces the frequency shift of generalized HOM interferometry by such a
temporal dilation. A delay $\tau$ and a scaling factor $r$ are applied to the same arm
(Fig.~\ref{fig:setup}). For separable photons and for classical fields, the coincidence probability then samples the scalogram of the input field, the squared modulus of a wavelet
transform, in which the analyzing function is scaled rather than
modulated~\cite{rioul_wavelets_1991,daubechies_ten_1992}. For spectrally entangled photons,
the coincidence probability compares the transformed joint amplitude with its copy in which
the two photons are exchanged. In both cases, the delay and the scaling can be estimated
jointly. Photon pairs with separable and entangled joint spectral amplitudes
are compared with classical fields whose relative phase between the arms is either
stabilized or randomized. In generalized HOM interferometers, the delay and the
frequency shift are usually applied to different arms and therefore commute. In the present
configuration, the scaling and the delay act on the same photon, and translations and
dilations do not commute.
The joint estimation of the delay and the scaling may therefore suffer from the
incompatibility typical of multiparameter quantum
metrology~\cite{szczykulska_multi-parameter_2016,ragy_compatibility_2016,albarelli_perspective_2020}.
The resources considered are those carried by the photons sent into the interferometer:
their central frequency, measured from the frequency left invariant by the scaling, their
bandwidth, the spectral correlations between them, and their number, which sets the basis of
the comparison with classical light. The analysis identifies which of these resources limits
the precision on each parameter and the role of spectral correlations in favoring one
parameter over the other. The analysis also quantifies the fraction of the quantum limit retrieved by
non-time-resolved coincidence counting, and compares this loss with that caused by detector
inefficiency~\cite{escher_general_2011,demkowicz-dobrzanski_quantum_2015}. Since the scaled
photon overlaps with the unscaled photon only over a limited range of scaling factors, the
dependence of the accessible information on the operating point is also characterized. All
these quantities are obtained in closed form for photons with Gaussian spectral amplitudes.
Finally, the comparison with classical light shows that the unit visibility and the
precision of the two-photon dip of separable photons can both be reproduced by a classical
field, but only with an optical phase reference, whereas entangled photons exceed this
precision for the parameter favored by their spectral correlations. Without such a reference, photon
pairs extract more information per photon than any classical state of light near the dip.

The paper is organized as follows. Section~\ref{sec:hom} recalls generalized HOM
interferometry with time and frequency shifts and introduces the delay--scaling
configuration for separable and entangled photons. Section~\ref{sec:classical} treats
classical fields and coherent states in the same interferometer. Section~\ref{sec:fisher}
analyzes the quantum Fisher information of photon pairs and the part of this information
accessible to coincidence counting. Section~\ref{sec:advantage} compares separable and entangled photon
pairs with phase-randomized or phase-stabilized classical light, and
Sec.~\ref{sec:conclusion} concludes.

% =====================================================================
\section{Generalized Hong--Ou--Mandel interferometry}
\label{sec:hom}
% =====================================================================

This section connects generalized HOM interferometry with time--frequency signal analysis.
The formalism and the physical implementation of the time scaling are recalled first. For
separable photons, the delay--frequency-shift interferometer is then shown to sample the
spectrogram of the input field, and the delay--scaling interferometer its scalogram, the
squared modulus of a wavelet transform, a multiresolution phase-space representation from
which the field can in principle be reconstructed. For entangled photons, the coincidence
probability is instead an overlap between the transformed joint amplitude and its copy with
exchanged photons.

\subsection{Time--frequency variables and time scaling}
\label{sec:tf}

The time and frequency degrees of freedom of single photons are treated as conjugate
quantum continuous variables~\cite{fabre_time-frequency_2022}, following the formalism
summarized in Appendix~\ref{app:tf}. Each photon occupies an auxiliary mode $a$, such as a
spatial or polarization mode. When the mode $a$ is occupied by a single photon, the frequency and time
operators obey the Heisenberg algebra
\begin{equation}
[\hat\omega_a,\hat t_b]=i\,\delta_{a,b}\,\mathds{1}_a.
\label{eq:ccr}
\end{equation}
This canonical commutation relation
relies on the narrowband approximation, in
which the bandwidth is small compared with the absolute optical frequency, and the
frequency range can then be extended to the whole real
line~\cite{blow_continuum_1990,fabre_time-frequency_2022}. The mode index is omitted below
for a single photon and replaced by the arm label, 1 or 2, for a photon pair. Three single-photon
unitaries are relevant: the delay $\D(\tau)=e^{i\tau\hat\omega}$, the frequency shift
$\Dfreq(\mu)=e^{-i\mu\hat t}$, and the time scaling $\hat S(r)$, defined by
\begin{equation}
\hat S^\dagger(r)\,\hat t\,\hat S(r)=r\,\hat t .
\label{eq:scaling-def}
\end{equation}
The time scaling transforms a temporal wave function $\psi(t)$ into $r^{-1/2}\psi(t/r)$,
where the prefactor ensures norm conservation. The temporal amplitude is stretched for
$r>1$ and compressed for $r<1$. Writing $r=e^{\zeta}$, the parameter $\zeta$ is additive
under composition of scalings, and the scaling is generated by the dilation operator
$\hat K$,
\begin{equation}
\hat S(e^{\zeta})=e^{i\zeta\hat K},\qquad
\hat K=\tfrac12\{\hat t,\hat\omega\}=\tfrac12\bigl(\hat t\,\hat\omega+\hat\omega\,\hat t\bigr),
\label{eq:dilgen}
\end{equation}
just as the delay is generated by $\hat\omega$. For a photon pair, these generators carry
the arm label, $\hat\omega_j$ and $\hat K_j$ with $j=1,2$.
In practice, a time scaling dilates the spectrum about a central frequency set by its
implementation, which is taken as the reference frequency from which $\hat\omega$ is
measured; for time lenses, this frequency is the reference frequency of the dispersive
elements, as discussed in Appendix~\ref{app:timelens}. Equation~\eqref{eq:scaling-def}
implies $\hat S^{\dagger}(r)\,\hat\omega\,\hat S(r)=\hat\omega/r$: every frequency component
of the photon is moved from $\omega$ to $\omega/r$, and the reference frequency, $\omega=0$,
is the fixed point of the transformation. The central frequency of the photons, denoted
$\omega_0$ below and measured from the reference frequency, differs in general from this
fixed point. In addition to dilating the envelope of the photon, the scaling thus moves the
central frequency of the photon from $\omega_0$ to $\omega_0/r$.

The time scaling is the temporal analogue of the magnification of the transverse profile of
a photon by an imaging system, which realizes the dilation operation on transverse
position--momentum variables~\cite{walborn_spatial_2010,tasca_continuous-variable_2011}.
Space--time duality maps diffraction onto dispersion and a thin lens onto a quadratic
temporal phase~\cite{kolner_space-time_1994,salem_application_2013}, and a time lens placed
between two dispersive elements therefore magnifies the temporal profile of a
pulse~\cite{kolner_temporal_1989}. A configuration realizing $\hat S(r)$ on the
basis of this analogy between transverse and time--frequency variables is detailed in Appendix~\ref{app:timelens}.

% ---------------------------------------------------------------------
\begin{figure*}[t]
\centering
\includegraphics[width=\textwidth]{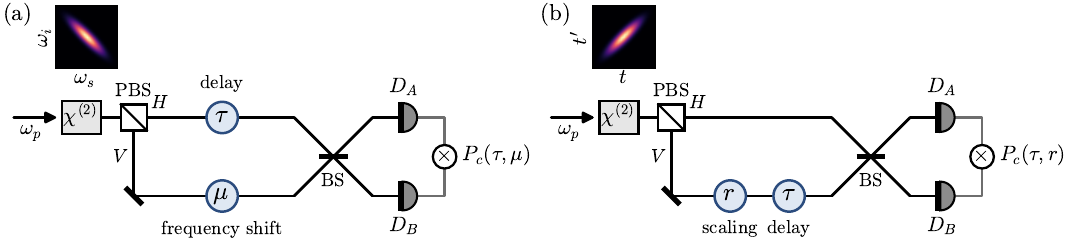}
\caption{Generalized Hong--Ou--Mandel interferometers. Photon pairs with orthogonal
polarizations, produced for instance by type-II spontaneous parametric down-conversion in a
$\chi^{(2)}$ crystal pumped at frequency $\omega_p$, are separated by a polarizing beam
splitter (PBS), brought to the same polarization, propagate in two arms and interfere on a
balanced beam splitter (BS); coincidences between the detectors $D_A$ and $D_B$, placed at
the output ports, are recorded.
(a)~Time--frequency-shift configuration: the two photons acquire a relative delay $\tau$
and a frequency shift $\mu$, and the coincidence probability $P_c(\tau,\mu)$ is recorded.
Inset: joint spectral intensity of a frequency-anticorrelated pair. (b)~Delay--scaling
configuration: one photon is scaled in time by $\hat S(r)$ and then delayed by $\tau$, and
the coincidence probability $P_c(\tau,r)$ is recorded. Inset: joint temporal intensity of
the same kind of pair, correlated in time.}
\label{fig:setup}
\end{figure*}
% ---------------------------------------------------------------------

\subsection{Time and frequency shifts}
\label{sec:tf-shifts}

In the generalized HOM configuration of Fig.~\ref{fig:setup}(a), the two photons of a pair
with joint temporal amplitude $\JTA(t,t')$ acquire a relative delay $\tau$ and a frequency
shift $\mu$, applied to different arms~\cite{douce_direct_2013,FabreSpectrogram}. The
coincidence probability reads
\begin{equation}
P_c(\tau,\mu)=\frac12\Bigl[1-\SC(\tau,\mu)\Bigr],
\label{eq:Pc-tf}
\end{equation}
where the overlap between the transformed two-photon amplitude and its copy with exchanged
photons is
\begin{equation}
\begin{split}
\SC(\tau,\mu)=\!\iint\!\dd t\,\dd t'\,&\JTA^{*}(t,t')\\
&\times\JTA(t'-\tau,t+\tau)\,e^{i\mu(t'-t-\tau)} .
\end{split}
\label{eq:SC-tf}
\end{equation}
For a separable amplitude $\JTA(t,t')=f(t)g(t')$, $\SC(\tau,\mu)$ reduces to the
spectrogram of $f(t)$ with window $g(t)$. For an entangled amplitude, $\SC(\tau,\mu)$ is no
longer a spectrogram, but samples a chronocyclic Wigner distribution of the
pair~\cite{douce_direct_2013}.
With two control parameters, the HOM interferometer thus scans the phase space of the input
state instead of recording a one-dimensional trace.

\subsection{Time shifts and time scalings}
\label{sec:shear}

Replacing the frequency shift by the time scaling leads to the configuration of
Fig.~\ref{fig:setup}(b). Photon 2 is scaled by $\hat S(r)$ and then delayed by $\tau$, and
the two photons are mixed on a balanced beam splitter.

For a pair in the state $\ket{\psi_0}=\iint\dd t\,\dd t'\,\JTA(t,t')\ket{t,t'}$, where $t$
and $t'$ refer to photons 1 and 2, respectively, the scaling $\hat S_2(r)$ of
Eq.~\eqref{eq:scaling-def} followed by the delay $\D_2(\tau)$, both applied to photon 2,
give the two-photon state
\begin{equation}
\begin{split}
\ket{\psi(\tau,r)}&=\D_2(\tau)\hat S_2(r)\ket{\psi_0}\\
&=\frac{1}{\sqrt r}\iint\!\dd t\,\dd t'\,
\JTA\!\left(t,\frac{t'-\tau}{r}\right)\ket{t,t'} .
\end{split}
\label{eq:psi}
\end{equation}
As detailed in Appendix~\ref{app:interf}, the coincidence probability takes the same form
as Eq.~\eqref{eq:Pc-tf},
\begin{equation}
P_c(\tau,r)=\frac12\Bigl[1-\SC(\tau,r)\Bigr],
\label{eq:Pc-shear}
\end{equation}
where the overlap now reads
\begin{equation}
\SC(\tau,r)=\frac1r\iint\!\dd t\,\dd t'\,
\JTA^{*}\!\left(t,\frac{t'-\tau}{r}\right)\JTA\!\left(t',\frac{t-\tau}{r}\right).
\label{eq:SC-gen}
\end{equation}
Equation~\eqref{eq:SC-gen} compares the two-photon amplitude with its copy in which the
times of the two photons are exchanged. The overlap $\SC(\tau,r)$ measures the
exchange symmetry of
the two-photon amplitude after the scaling and the delay, which reduces to the
indistinguishability of the two photons for a separable pair. Relabeling the integration
variables shows that $\SC^{*}(\tau,r)=\SC(\tau,r)$: the overlap is real. At the
origin, $(\tau,r)=(0,1)$, the
overlap equals unity for an amplitude symmetric under exchange of the photons and $-1$ for
an antisymmetric one, which turns the dip into a peak.

The two-photon states considered below factorize in the collective coordinates
$t_\pm=(t\pm t')/\sqrt2$, with the joint temporal amplitude
\begin{equation}
\JTA(t,t')=\varphi_-(t_-)\,\varphi_+(t_+),
\label{eq:collective}
\end{equation}
where the functions of the collective coordinates are the Gaussian amplitudes
\begin{equation}
\begin{aligned}
\varphi_-(t_-)&=\frac{e^{-t_-^{2}/2\sigma_-^{2}}}{(\pi\sigma_-^{2})^{1/4}},\\
\varphi_+(t_+)&=\frac{e^{-t_+^{2}/2\sigma_+^{2}}}{(\pi\sigma_+^{2})^{1/4}}\,
e^{-i\sqrt2\,\omega_0t_+}.
\end{aligned}
\label{eq:phipm}
\end{equation}
Here $\sigma_\pm$ are the temporal widths along the collective coordinates and $\omega_0$ is
the central frequency of each photon, measured from the reference frequency. The
corresponding joint spectral amplitude is also
Gaussian, and this model describes spontaneous parametric down-conversion with a Gaussian
pump and phase matching~\cite{law_continuous_2000}. The regime $\sigma_+\gg\sigma_-$
describes photons tightly correlated in time and anticorrelated in frequency, while
$\sigma_+=\sigma_-$ corresponds to a separable pair.

\subsubsection{Separable pairs: the scalogram}

For a separable amplitude $\JTA(t,t')=f(t)g(t')$, the double integral of
Eq.~\eqref{eq:SC-gen} factorizes, and the overlap becomes
\begin{equation}
\SC(\tau,r)=\frac1r\left|\int\!\dd t\,f^{*}(t)\,g\!\left(\frac{t-\tau}{r}\right)\right|^{2}.
\label{eq:SC-shear}
\end{equation}
Equation~\eqref{eq:SC-shear} is the \emph{scalogram} of $f(t)$, that is, the squared modulus of
its continuous wavelet transform with mother wavelet
$g(t)$~\cite{Mallat1999,Cohen1995,rioul_wavelets_1991}. Like the spectrogram, the scalogram
determines the signal up to a global phase for suitable wavelets, and multiscale phase
retrieval reconstructs the signal stably~\cite{mallat_phase_2015,waldspurger_phase_2017}, or
blindly when $g(t)$ is unknown~\cite{Geib:19}.

\subsubsection{Gaussian spectral amplitudes}
\label{sec:surface}

\begin{figure}[t]
\centering
\includegraphics[width=\columnwidth]{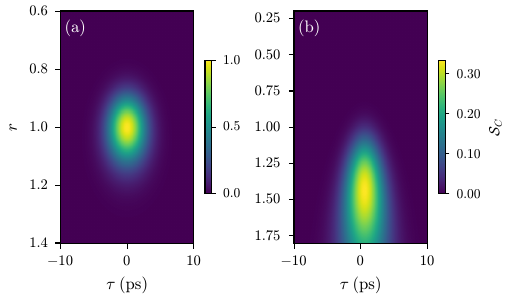}
\caption{Scalogram $\SC(\tau,r)$, Eq.~\eqref{eq:SC-shear}, for separable Gaussian
amplitudes, Eq.~\eqref{eq:gauss-general}. (a)~Matched photons, $t_{c,f}=t_{c,g}=0$,
$\sigma_f=\sigma_g=2$~ps, $\omega_f=\omega_g=2\pi$~rad\,ps$^{-1}$: the surface is centered
on $(\tau,r)=(0,1)$, Eq.~\eqref{eq:SCexact}. (b)~Mismatched photons, $t_{c,f}=0.5$~ps,
$t_{c,g}=0$, $\sigma_g=4\sigma_f=2$~ps, $\omega_g=1.5\,\omega_f=3\pi$~rad\,ps$^{-1}$: the
combined shift, width mismatch and central-frequency detuning displace and deform the
scalogram along both axes.}
\label{fig:scalogram}
\end{figure}

Setting $\sigma_+=\sigma_-=\sigma$ in Eq.~\eqref{eq:phipm} gives the separable pair
$\JTA(t,t')=f(t)g(t')$ with the identical single-photon temporal amplitudes
\begin{equation}
f(t)=g(t)=\frac{1}{\sqrt{\sigma\sqrt\pi}}
\exp\!\left(-\frac{t^{2}}{2\sigma^{2}}\right)e^{-i\omega_0 t},
\label{eq:gauss}
\end{equation}
where $\omega_0=2\pi f_0$. The corresponding single-photon spectral amplitudes are Gaussian,
centered at the central frequency $\omega_0$ with a spectral width $1/\sigma$, and $g(t)$ is
a Morlet-type wavelet. Inserting Eq.~\eqref{eq:gauss} into Eq.~\eqref{eq:SC-shear} gives the
scalogram in closed form,
\begin{equation}
\SC(\tau,r)=\frac{2r}{1+r^{2}}
\exp\!\left[-\frac{\tau^{2}/\sigma^{2}
+\omega_0^{2}\sigma^{2}(r-1)^{2}}{1+r^{2}}\right].
\label{eq:SCexact}
\end{equation}
The surface reaches its maximum $\SC(0,1)=1$, the point of perfect indistinguishability, as
shown in
Fig.~\ref{fig:scalogram}(a). The prefactor $2r/(1+r^{2})$ is the overlap penalty of
dilating one photon relative to the other and equals unity only at $r=1$. In the exponent,
the two parameters enter on an unequal footing: $\tau$ through the displacement in units of
the temporal width, $\tau^{2}/\sigma^{2}$, and $r$ through the dilation $r-1$ multiplied by
the central frequency in units of the spectral width, $\omega_0^{2}\sigma^{2}(r-1)^{2}$. The
latter term reflects the displacement of the central frequency from $\omega_0$ to
$\omega_0/r$ produced by the scaling. For general Gaussian amplitudes
\begin{equation}
\begin{aligned}
f(t)&=\frac{e^{-(t-t_{c,f})^{2}/2\sigma_f^{2}}}{\sqrt{\sigma_f\sqrt\pi}}\,e^{-i\omega_f t},\\
g(t)&=\frac{e^{-(t-t_{c,g})^{2}/2\sigma_g^{2}}}{\sqrt{\sigma_g\sqrt\pi}}\,e^{-i\omega_g t},
\end{aligned}
\label{eq:gauss-general}
\end{equation}
of center times $t_{c,f}$ and $t_{c,g}$, temporal widths $\sigma_f$ and $\sigma_g$ and
central frequencies $\omega_f$ and $\omega_g$, the integral of Eq.~\eqref{eq:SC-shear}
remains Gaussian, and any mismatch between $f(t)$ and $g(t)$ displaces and deforms the
surface, as illustrated in Fig.~\ref{fig:scalogram}(b).

% ---------------------------------------------------------------------
% ---------------------------------------------------------------------

% =====================================================================
\section{Delay--scaling interferometry with classical fields}
\label{sec:classical}
% =====================================================================

\begin{figure}[t]
\centering
\includegraphics[width=\columnwidth]{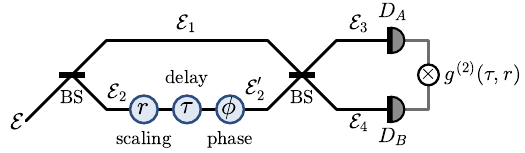}
\caption{Classical analogue of the delay--scaling interferometer. The input field
$\mathcal E(t)$ is split on a balanced beam splitter (BS) into $\mathcal E_1(t)$ and
$\mathcal E_2(t)$. The first copy is not modified; the second is scaled by $r$, delayed by
$\tau$ and acquires a relative phase $\phi$, which gives $\mathcal E_2'(t,\tau,r,\phi)$. The
fields $\mathcal E_1(t)$ and $\mathcal E_2'(t,\tau,r,\phi)$ are recombined on a second BS,
whose output fields $\mathcal E_3(t,\tau,r,\phi)$ and $\mathcal E_4(t,\tau,r,\phi)$, in the
ports 3 and 4, are detected by $D_A$ and $D_B$, and the detected energies are correlated to
give $g^{(2)}(\tau,r)$.}
\label{fig:setup-classical}
\end{figure}

The interferometer of Fig.~\ref{fig:setup}(b) is now fed with classical light, as sketched in
Fig.~\ref{fig:setup-classical}. A pulsed laser delivers a train of identical pulses of field
$\mathcal E(t)$, in the temporal mode of the photons. Each pulse is split on a first balanced
beam splitter. The pulse in the first arm is left unchanged, while the pulse in the second arm
is scaled by a time lens, delayed by $\tau$ and phase shifted by the relative phase $\phi$
between the two arms. The two pulses are recombined on a second balanced beam splitter, whose
output ports 3 and 4 are monitored by two slow detectors $D_A$ and $D_B$, which integrate the
energy of each pulse. The energies recorded pulse by pulse in the two ports are then
correlated, which gives the classical counterpart of the coincidence rate of photon pairs.
The outcome depends on the statistics of the relative phase: a stabilized phase leaves the
two detectors uncorrelated, a uniformly distributed phase reproduces the 50\% visibility
limit of classical intensity interferometry, and a complete dip is obtained if and only if
the phase is switched between two opposite values.

% ---------------------------------------------------------------------
% ---------------------------------------------------------------------

The relative phase $\phi$ is set by the optical path difference between the arms and is, in
general, not deterministic: $\phi$ is described by a distribution $P(\phi)$. For picosecond
delays, much shorter than the coherence time of the laser, the relative phase follows the
slow drift of the optical path difference and spreads over the circle during the acquisition
time: $P(\phi)$ tends to the uniform distribution on the circle, as for a free-running laser
at delays longer than its coherence time~\cite{Lax1967ClassicalNoiseV,1071522}. Under active
stabilization of the optical path difference, locked for instance to a frequency-stabilized
reference laser~\cite{van_rees_long-term_2023}, $P(\phi)$ collapses to $\delta(\phi-\phi')$,
where $\phi'$ is the set point. A phase modulator can also switch the relative phase between
chosen values from pulse to pulse~\cite{Sadana_2019}.

For a fixed relative phase, the energy detected in output port $k\in\{3,4\}$ is
$\bar I_k(\tau,r,\phi)=\int\dd t\,|\mathcal E_k(t,\tau,r,\phi)|^{2}$, where
$\mathcal E_k(t,\tau,r,\phi)$ is the field in that port, and the integral runs over the whole
pulse, as for the photon pairs. The correlation between the two outputs is quantified by the
normalized cross-correlation of these energies, defined as
\begin{equation}
g^{(2)}(\tau,r)=
\frac{\bigl\langle\bar I_3(\tau,r,\phi)\,\bar I_4(\tau,r,\phi)\bigr\rangle_\phi}
{\bigl\langle\bar I_3(\tau,r,\phi)\bigr\rangle_\phi\,
\bigl\langle\bar I_4(\tau,r,\phi)\bigr\rangle_\phi},
\label{eq:g2def}
\end{equation}
where $\langle\cdot\rangle_\phi=\int\dd\phi\,P(\phi)\,(\cdot)$ denotes the average over the
relative phase. For an ideal photon pair, $g^{(2)}(0,1)=0$ at the bottom of the HOM dip. A
cross-correlation below unity, unlike an autocorrelation below unity, is not a signature of
non-classicality: the Cauchy--Schwarz inequality bounds the cross-correlation of classical
fields only from above~\cite{mandel_optical_1995}. For a delay, a coincidence dip of
visibility close to unity has been obtained with classical pulses whose relative phase is
chosen at random between $0$ and $\pi$~\cite{Sadana_2019}, and related results for frequency
shifts were reported in Ref.~\cite{Kurzyna:22}. The analysis below extends these results to
the scaling and shows that such binary phase distributions are the only ones that produce a
complete dip.

Let $A=\int\dd t\,|\mathcal E(t)|^{2}$ be the energy of the input field. The mode algebra of
Appendix~\ref{app:classical} gives the energies detected in the two output ports,
\begin{equation}
\bar I_{3,4}(\tau,r,\phi)=\frac{A}{2}\Bigl[1\pm\Re\!\left(\SE(\tau,r)\,e^{-i\phi}\right)\Bigr],
\label{eq:I34}
\end{equation}
where the normalized overlap between the unmodified copy and the scaled and delayed one is
defined as
\begin{equation}
\SE(\tau,r)=\frac{1}{A\sqrt r}\int\!\dd t\;\mathcal E^{*}(t)\,
\mathcal E\!\left(\frac{t-\tau}{r}\right),
\label{eq:SE}
\end{equation}
and satisfies $\SE(0,1)=1$. This overlap is the wavelet transform of $\mathcal E(t)$ with
itself, and its squared modulus is the classical counterpart of the scalogram of
Eq.~\eqref{eq:SC-shear}. Inserting Eq.~\eqref{eq:I34} into Eq.~\eqref{eq:g2def} expresses
the normalized cross-correlation in terms of the first two moments of the interference term
$\Re[\SE(\tau,r)\,e^{-i\phi}]$,
\begin{equation}
g^{(2)}(\tau,r)=
\frac{1-\bigl\langle\Re^{2}\!\left(\SE(\tau,r)\, e^{-i\phi}\right)\bigr\rangle_\phi}
{1-\bigl\langle\Re\!\left(\SE(\tau,r)\, e^{-i\phi}\right)\bigr\rangle_\phi^{2}} .
\label{eq:g2master}
\end{equation}
The numerator involves the second moment of the interference term, and the denominator the
square of its first moment. A value $g^{(2)}(\tau,r)<1$ therefore requires a phase
distribution with a large second moment and a small first moment, as the following three
cases illustrate.

\emph{(i) Stabilized phase.} For $P(\phi)=\delta(\phi-\phi')$, the two averages coincide,
and the normalized cross-correlation equals unity, $g^{(2)}(\tau,r)=1$, whatever the delay,
the scaling and the set point $\phi'$. In the absence of any randomness
of the phase, the energies detected at the two outputs are not correlated. The parameters are
not lost, however: they are carried by the first-order interference. The mean energies
detected at the two outputs, proportional to $1\pm\Re[\SE(\tau,r)e^{-i\phi'}]$, depend on the
delay and the scaling, and one output becomes dark at $(\tau,r)=(0,1)$ for $\phi'=0$: the
first-order signal reaches unit visibility, like the two-photon dip. These mean energies sample
the real part of the wavelet transform $\SE(\tau,r)$ itself, and not its squared modulus.

\emph{(ii) Uniform phase.} For $P(\phi)$ uniform on the circle,
$\langle\Re[\SE(\tau,r)e^{-i\phi}]\rangle_\phi=0$ and
$\langle\Re^{2}[\SE(\tau,r)e^{-i\phi}]\rangle_\phi=|\SE(\tau,r)|^{2}/2$, and
Eq.~\eqref{eq:g2master} gives $g^{(2)}(\tau,r)=1-|\SE(\tau,r)|^{2}/2$. The classical scalogram $|\SE(\tau,r)|^{2}$ then
appears with a visibility of 50\%, the familiar limit of classical intensity interferometry
with random phases, and $g^{(2)}(0,1)=1/2$.

\emph{(iii) Binary phase.} For $P(\phi)=p\,\delta(\phi)+(1-p)\,\delta(\phi-\pi)$ and a real
overlap, $\langle\Re[\SE(\tau,r)e^{-i\phi}]\rangle_\phi=(2p-1)\SE(\tau,r)$ and
$\langle\Re^{2}[\SE(\tau,r)e^{-i\phi}]\rangle_\phi=\SE^{2}(\tau,r)$, and the normalized
cross-correlation of Eq.~\eqref{eq:g2master} reads
\begin{equation}
g^{(2)}(\tau,r)=\frac{1-\SE^{2}(\tau,r)}{1-(2p-1)^{2}\SE^{2}(\tau,r)} .
\label{eq:g2binary}
\end{equation}
At $(\tau,r)=(0,1)$, where $\SE(0,1)=1$, the numerator vanishes, and
$g^{(2)}(0,1)=0$ for every weight $p$ strictly between $0$ and $1$. A classical field
therefore reproduces the vanishing coincidence rate of a perfect HOM dip. The weight $p$
affects only the width of the dip in the $(\tau,r)$ plane, while the endpoints
$p\in\{0,1\}$ return to case~(i).

Binary distributions are the only ones that produce a complete dip. Since
$\SE(0,1)=1$, the interference term reduces to $\cos\phi$ at this point.
Equation~\eqref{eq:g2master} then vanishes if and only if
$\langle\cos^{2}\phi\rangle_\phi=1$ while $\langle\cos\phi\rangle_\phi^{2}<1$, that is, if and
only if $P(\phi)$ is supported on $\{0,\pi\}$ with nonzero weight on both points. The
distributions that produce a complete dip thus form the one-parameter family of
case~(iii).

In each realization of case~(iii), all the light leaves through a single port, which
changes randomly from shot to shot. The vanishing coincidence rate is thus a consequence of
ensemble averaging over a bimodal phase, not of photon indivisibility. The emulation of the
dip therefore requires an optical phase reference, to switch the relative phase between two
opposite values, but excludes a deterministic phase. A deterministic phase removes the
coincidence dip, but this is no loss of information: the dependence on the
parameters is then carried by the mean port energies, \textit{i.e.}, by first-order interference,
which reaches unit visibility at a dark fringe and requires no ensemble averaging.
Conversely, the randomization that creates the dip averages out the first-order signal.

A continuous-mode coherent state with a relative phase distributed according to $P(\phi)$
gives the same predictions, as required by the optical equivalence
theorem~\cite{glauber_coherent_1963,sudarshan_equivalence_1963}, whether or not its global
phase is randomized, as for a laser without an external phase
reference~\cite{molmer_optical_1997,van_enk_quantum_2002}. The explicit calculation is
given in Appendix~\ref{app:coherent}, which also shows that, at fixed phase, the photon
counts in the two output ports are independent Poisson variables. A dip below $1/2$,
including a vanishing coincidence rate, therefore does not certify a non-classical input.
% % =====================================================================
\section{Precision limits for delay and scaling estimation}
\label{sec:fisher}
% =====================================================================

This section quantifies the precision attainable with photon pairs on the delay and the
scaling factor. General properties, valid for any two-photon state, are derived first. At the level of
the quantum Fisher information (QFI), the delay and the scaling are limited by different
resources, the bandwidth of the scaled photon and the product of its central frequency and
duration, and the two parameters are incompatible. Coincidence counting retrieves at most one half of the QFI for
separable pairs. These results are then evaluated in closed form for Gaussian spectral
amplitudes: the information of coincidence counting is confined to a narrow band of scaling
factors, and spectral correlations determine which of the two parameters coincidence
counting reads out.

The two parameters are collected in the vector $\bm\theta=(\tau,r)$, and
$\partial_i\equiv\partial/\partial\theta_i$. The estimation-theory tools used below---the
Fisher information matrix (FIM) $\Fc_{ij}$, the
quantum Fisher information matrix (QFIM) $\Fq_{ij}$ and the Cram\'er--Rao bound---are
summarized in Appendix~\ref{app:estimation}, following
Refs.~\cite{helstrom1976quantum,Liu_2020}. For a pure state $\ket{\psi}$, the QFIM is given
by
\begin{equation}
\Fq_{ij}=4\,\Re\bigl(\braket{\partial_i\psi|\partial_j\psi}
-\braket{\partial_i\psi|\psi}\braket{\psi|\partial_j\psi}\bigr).
\label{eq:qfi-pure}
\end{equation}
For $N$ independent repetitions of a measurement with an invertible FIM $\Fc$, the
covariance matrix of any unbiased estimator $\hat{\bm\theta}$ obeys the Cram\'er--Rao
inequalities
$\mathrm{cov}(\hat{\bm\theta})\succeq N^{-1}\Fc^{-1}\succeq N^{-1}\Fq^{-1}$, where
$A\succeq B$ means that the matrix $A-B$ is positive semidefinite. The diagonal
elements of the inverse satisfy $(\Fc^{-1})_{ii}\ge1/\Fc_{ii}$, with equality when the
off-diagonal elements vanish. A joint estimate is summarized by the weighted total variance
$\operatorname{Tr}[W\,\mathrm{cov}(\hat{\bm\theta})]$, where the positive weight matrix $W$
sets the relative importance of $\tau$ and $r$. The matrix inequality then gives the scalar
bound
\begin{equation}
\operatorname{Tr}[W\,\mathrm{cov}(\hat{\bm\theta})]\ge\frac{C_S}{N},\qquad
C_S=\operatorname{Tr}\bigl(W\Fq^{-1}\bigr),
\label{eq:CS}
\end{equation}
where $C_S$ is the bound associated with the symmetric logarithmic derivative (SLD).

% ---------------------------------------------------------------------
\subsection{General properties of the quantum Fisher information}
\label{sec:qfi}
% ---------------------------------------------------------------------

\subsubsection{QFIM of an arbitrary two-photon state}

Both parameters act on photon 2 only: the delay is generated by $\hat\omega_2$ and the
scaling by the dilation operator $\hat K_2$ of Eq.~\eqref{eq:dilgen}. For a pure state and a
parameter imprinted by a unitary with generator $\hat G$, the QFI is
$4\Var(\hat G)$~\cite{helstrom1976quantum,Liu_2020}. Applied to these two generators and to
the state of Eq.~\eqref{eq:psi}, Eq.~\eqref{eq:qfi-pure} gives, for an arbitrary initial
two-photon state $\ket{\psi_0}$,
\begin{equation}
\begin{aligned}
\Fq_{\tau\tau}&=\frac{4}{r^{2}}\Var(\hat\omega_2),\qquad
\Fq_{rr}=\frac{4}{r^{2}}\Var(\hat K_2),\\
\Fq_{\tau r}&=\frac{4}{r^{2}}\Bigl(\tfrac12\braket{\{\hat\omega_2,\hat K_2\}}
-\braket{\hat\omega_2}\braket{\hat K_2}\Bigr),
\end{aligned}
\label{eq:qfi-gen}
\end{equation}
where all moments are taken in $\ket{\psi_0}$ and involve the reduced state of photon 2
only. For a separable amplitude $\JTA(t,t')=f(t)g(t')$, these moments reduce to five
integrals of the single-photon amplitude $g(u)$ of the scaled photon,
\begin{equation}
\begin{aligned}
J_1&=\!\int\!\dd u\,|\partial_u g(u)|^{2}, &
J_2&=\!\int\!\dd u\,u^{2}|\partial_u g(u)|^{2},\\
J_3&=\!\int\!\dd u\,u\,g^{*}(u)\,\partial_u g(u), &
J_4&=\!\int\!\dd u\,g^{*}(u)\,\partial_u g(u),\\
J_5&=\!\int\!\dd u\,u\,|\partial_u g(u)|^{2}, &&
\end{aligned}
\label{eq:moments-sep}
\end{equation}
and the elements of the QFIM read, as derived in Appendix~\ref{app:qfi-sep},
\begin{align}
\Fq_{\tau\tau}&=\frac{4}{r^{2}}\left(J_1-|J_4|^{2}\right),
\label{eq:Ftt-sep}\\
\Fq_{rr}&=\frac{4}{r^{2}}\left(J_2-|J_3|^{2}\right),
\label{eq:Frr-sep}\\
\Fq_{r\tau}&=\frac{4}{r^{2}}\,\Re\!\left(J_5-J_3^{*}J_4\right).
\label{eq:Frt-sep}
\end{align}
For an entangled amplitude, the same structure holds with $J_n$ replaced by the double
integrals $\tilde J_n$ of $\JTA(t,t')$ given in Appendix~\ref{app:qfi-ent}.

\subsubsection{Dependence on the parameters}

Equation~\eqref{eq:qfi-gen} expresses the QFIM through moments of the initial state
$\ket{\psi_0}$, which carry no dependence on the parameters. The delay, applied last, only
translates the photon in time and leaves these moments unchanged, and the QFIM is therefore
independent of $\tau$. The scaling factor enters only through the prefactor $1/r^{2}$, common
to all elements. For the scaling, this prefactor results from the change of parameter
$r=e^{\zeta}$ of Eq.~\eqref{eq:dilgen}: the QFI $\Fq_{\zeta\zeta}=4\Var(\hat K_2)$ of the
additive parameter $\zeta$ does not depend on $\zeta$, and the transformation rule of the
Fisher information gives $\Fq_{rr}=(\dd\zeta/\dd r)^{2}\Fq_{\zeta\zeta}=\Fq_{\zeta\zeta}/r^{2}$.
The precision on $\zeta$, \textit{i.e.}, the relative precision $\Delta r/r$, is thus the same
for all scaling factors, and the growth of $\Fq_{rr}$ for a compressed photon ($r<1$) only
reflects the parametrization. For the delay, the prefactor expresses the broadening of the
spectrum of the compressed photon, whose spectral variance grows as $1/r^{2}$. The QFIM
has no optimum in $r$, and the attainable scaling factors are set in practice by
the time lenses of Appendix~\ref{app:timelens}. Electro-optic time lenses have stretched single
photons in time, \textit{i.e.}, compressed their bandwidth, sixfold~\cite{Karpi_ski_2016} and, in a
picosecond-to-nanosecond interface, by more than two orders of
magnitude~\cite{sosnicki_interface_2023}, which corresponds to $r>1$.

\subsubsection{Different resources for the delay and the scaling}

The delay QFI $\Fq_{\tau\tau}$ is set by the spectral variance of the scaled
photon, \textit{i.e.}, by its bandwidth, and not by its central frequency. For an amplitude whose only
phase is the carrier, $g(u)=a(u)e^{-i\omega_0u}$ with a real envelope $a(u)$, the integrals
of Eq.~\eqref{eq:moments-sep} give instead
\begin{equation}
\Fq_{rr}=\frac{4}{r^{2}}\Bigl[\omega_0^{2}\Var(\hat t_2)
+\int\!\dd u\,u^{2}\,[\partial_ua(u)]^{2}-\tfrac14\Bigr],
\label{eq:Frr-carrier}
\end{equation}
where the last two terms depend on the envelope only. This decomposition reflects that of
the dilation generator, $\hat K=\omega_0\hat t+\hat K_c$, where
$\hat K_c=\tfrac12\{\hat t,\hat\omega-\omega_0\}$ dilates the photon about its central
frequency. The first term of Eq.~\eqref{eq:Frr-carrier} is the QFI of the displacement
$\omega_0(1/r-1)$ of the central frequency, Sec.~\ref{sec:tf}, generated by $\omega_0\hat t$,
and the last two terms, equal to $4\Var(\hat K_c)/r^{2}$, are the QFI of the dilation of the
envelope. The scaling QFI is thus dominated by
the product of the central frequency and the duration of the scaled photon. For a central
frequency large compared with the bandwidth, a small dilation is detected mainly through the
displacement of the central frequency, as in the narrowband description of the Doppler effect,
and the dilation of the envelope contributes a relative correction of the order of the squared
ratio of the bandwidth to the central frequency; this contribution matters only when the
central frequency of the photons approaches the frequency left invariant by the scaling.
Improving the delay and the
scaling resolutions calls for different spectral engineering: a larger bandwidth for $\tau$,
a larger product of the central frequency and the duration for $r$. For the same amplitude,
$\Fq_{r\tau}=(4/r^{2})\int\dd u\,u\,[\partial_ua(u)]^{2}$, which vanishes for an envelope
even about $t=0$, the time left invariant by the scaling, Appendix~\ref{app:timelens}. The delay and the scaling are then statistically uncorrelated at the quantum
level, and $(\Fq^{-1})_{ii}=1/\Fq_{ii}$.

\subsubsection{Incompatibility}

A vanishing $\Fq_{r\tau}$ does not guarantee that a single
measurement saturates both SLD bounds. For pure states, the additional condition is the
vanishing of the mean Uhlmann curvature~\cite{ragy_compatibility_2016,carollo_quantumness_2019},
defined for the two parameters $\tau$ and $r$ as
\begin{equation}
\Uc_{\tau r}=4\,\Im\bigl(\braket{\partial_\tau\psi|\partial_r\psi}
-\braket{\partial_\tau\psi|\psi}\braket{\psi|\partial_r\psi}\bigr).
\label{eq:uhlmann}
\end{equation}
This curvature is proportional to the mean commutator of the two generators.
Since
$[\hat K_2,\hat\omega_2]=-i\hat\omega_2$,
\begin{equation}
\Uc_{\tau r}=\frac{2\braket{\hat\omega_2}}{r^{2}}
\label{eq:uhlmann-gen}
\end{equation}
depends only on the mean frequency $\braket{\hat\omega_2}=\omega_0$ of the scaled photon,
whatever its spectral shape and correlations. The incompatibility is quantified by the
measure~\cite{carollo_quantumness_2019}
\begin{equation}
\mathcal R\equiv\frac{|\Uc_{\tau r}|}{\sqrt{\det\Fq}},\qquad
\det\Fq=\Fq_{\tau\tau}\Fq_{rr}-\Fq_{\tau r}^{2},
\label{eq:incompat}
\end{equation}
with $\mathcal R\in[0,1]$. Since both $\Uc_{\tau r}$ and $\sqrt{\det\Fq}$ scale as
$1/r^{2}$, $\mathcal R$ does not depend on $r$. For $\Fq_{\tau r}=0$, the measure reads
$\mathcal R=|\omega_0|/\sqrt{4\Var(\hat\omega_2)\Var(\hat K_2)}$, and decreases whenever the
spectral variance or the dilation variance of the scaled photon grows at fixed mean
frequency. The SLD bound of Eq.~\eqref{eq:CS} is reached only if a single measurement is
optimal for both parameters, which requires $\Uc_{\tau r}=0$. Otherwise, the tightest
attainable bound is the Holevo bound
$C_H$~\cite{holevo_probabilistic_2011,albarelli_perspective_2020}, reached asymptotically by
collective measurements on many copies of the state, and
$C_S\le C_H\le(1+\mathcal R)\,C_S$~\cite{carollo_quantumness_2019}. Since $\mathcal R\le1$,
the joint estimation of $\tau$ and $r$ costs at most twice the SLD bound. The penalty
disappears only for $\omega_0=0$, \textit{i.e.}, when the mean frequency of the scaled photon
coincides with the frequency left invariant by the dilation. The curvature originates in
the term $\omega_0\hat t$ of the decomposition $\hat K=\omega_0\hat t+\hat K_c$, since the
commutator $[\hat K_c,\hat\omega]=-i(\hat\omega-\omega_0)$ has a vanishing mean. For a central
frequency large compared with the bandwidth, the delay and the scaling are thus incompatible in
the same way as a delay and a frequency shift applied to the same photon, whose generators have
the constant commutator of Eq.~\eqref{eq:ccr}, and for which $\mathcal R$ equals unity for a
transform-limited Gaussian amplitude. In contrast with that case, the mean Uhlmann curvature of
the delay and the scaling depends on the state through its mean frequency. The incompatibility is moreover a property of
the encoding of both parameters on a single photon, as in the ranging of a moving target,
rather than of the HOM measurement. Applying the delay $-\tau$ to photon 1 and the scaling
to photon 2 leaves the overlap of Eq.~\eqref{eq:SC-gen} unchanged, since a common delay of
both photons commutes with their exchange, but makes the two generators commute and cancels
the mean Uhlmann curvature.

% ---------------------------------------------------------------------
\subsection{Fisher information of coincidence counting}
\label{sec:cfi}
% ---------------------------------------------------------------------

The measurement considered here is non-time-resolved photon counting at the two output
ports, with a loss probability
$\varepsilon$, \textit{i.e.}, a detection efficiency $1-\varepsilon$. The FIM of this measurement,
derived in Appendix~\ref{app:fisher-cc} from the outcome probabilities of
Appendix~\ref{app:interf}, reads
\begin{equation}
\begin{split}
\Fc_{ij}(\tau,r)={}&\frac{(1-\varepsilon)^{2}}{2}\,
\partial_i\SC(\tau,r)\,\partial_j\SC(\tau,r)\\
&\times\left[\frac{1}{1-\SC(\tau,r)}+\frac{1}{\frac{1+3\varepsilon}{1-\varepsilon}+\SC(\tau,r)}\right].
\end{split}
\label{eq:CFI}
\end{equation}
This FIM has two properties. First, the FIM has rank one, because all outcome probabilities
depend on $\bm\theta$ through $\SC(\tau,r)$ alone. At a single setting, coincidence counting
thus informs on a single combination of $\tau$ and $r$. Joint estimation requires
measurements at several operating points, obtained by adding known offsets to the delay and
to the scaling, at which the gradients of $\SC(\tau,r)$ are not parallel, or prior knowledge of
one parameter, and the diagonal elements discussed
below are single-parameter information with the other parameter known. Second, loss reduces
the information by the factor $(1-\varepsilon)^{2}$ at the dip, where the term
$1/[1-\SC(\tau,r)]$ dominates, and by slightly more elsewhere.

\subsubsection{Accessible fraction of the QFI}
\label{sec:accessible}

At the dip and without loss, coincidence counting retrieves a fixed fraction of the QFI,
whose origin is general. Let $\hat G_j$ denote the generator of the parameter on photon
$j$, $\hat\omega_j$ or $\hat K_j$ of Eq.~\eqref{eq:dilgen}, taken at $r=1$. For an input
symmetric under exchange of the two photons, the QFI $4\Var(\hat G_2)$ of Eq.~\eqref{eq:qfi-gen} splits into the variances
of the relative and collective generators,
\begin{equation}
\Fq=\Var(\hat G_1-\hat G_2)+\Var(\hat G_1+\hat G_2).
\label{eq:split}
\end{equation}
The HOM overlap reads $\SC(\theta)=\braket{\psi_0|e^{-i\theta(\hat G_1-\hat G_2)}|\psi_0}$,
as shown in Appendix~\ref{app:fisher-cc}, and coincidence counting at the dip yields
exactly $\Fc=\Var(\hat G_1-\hat G_2)$. Coincidence counting is therefore insensitive to the
collective generator $\hat G_1+\hat G_2$, which delays or dilates both photons together and
can only be detected against an external time reference. For a separable pair of identical
photons, the two terms of Eq.~\eqref{eq:split} are equal whatever the single-photon spectral
amplitude, and coincidence counting retrieves exactly one half of the QFI. Equivalently,
coincidence counting saturates the QFI of the \emph{relative} parameter, defined by applying
$\pm\theta/2$ to the two arms. For the delay, this is the quantum limit considered in
Ref.~\cite{triggiani_ultimate_2023}. For separable photons, the factor one half lost by
coincidence counting equals the effect of a detection efficiency $1-\varepsilon=1/\sqrt2\simeq0.71$
of each detector, since loss reduces the information at the dip by the factor
$(1-\varepsilon)^{2}$. For a separable pair, one half of the QFI is moreover an upper
bound at every operating point, as shown in Appendix~\ref{app:fisher-cc}.

\subsubsection{Imperfect two-photon interference}
\label{sec:visibility}

The results above assume perfect two-photon interference. A residual distinguishability of the
photons, for instance in polarization or in the spatial mode, or accidental coincidences,
due for instance to multi-pair emission, reduce the
visibility $V$ of the dip and replace $\SC(\tau,r)$ by $V\SC(\tau,r)$ in
Eq.~\eqref{eq:Pc-shear}. An imperfect implementation of the scaling, such as the finite
temporal aperture of a time lens, distorts instead the dependence of $\SC(\tau,r)$ on the
parameters, and is not described by a constant visibility. The term $1/[1-V\SC(\tau,r)]$ then remains finite at the dip, where
$\partial_i\SC(\tau,r)$ vanishes. The information then vanishes at the dip, and the maximum
of the information moves to the flanks, as analyzed for the delay in Ref.~\cite{meskine_approaching_2024}.

% ---------------------------------------------------------------------
\subsection{Gaussian closed forms}
\label{sec:closedforms}
% ---------------------------------------------------------------------

\subsubsection{Separable pairs}

\begin{figure*}[tp]
\centering
\includegraphics[width=\textwidth]{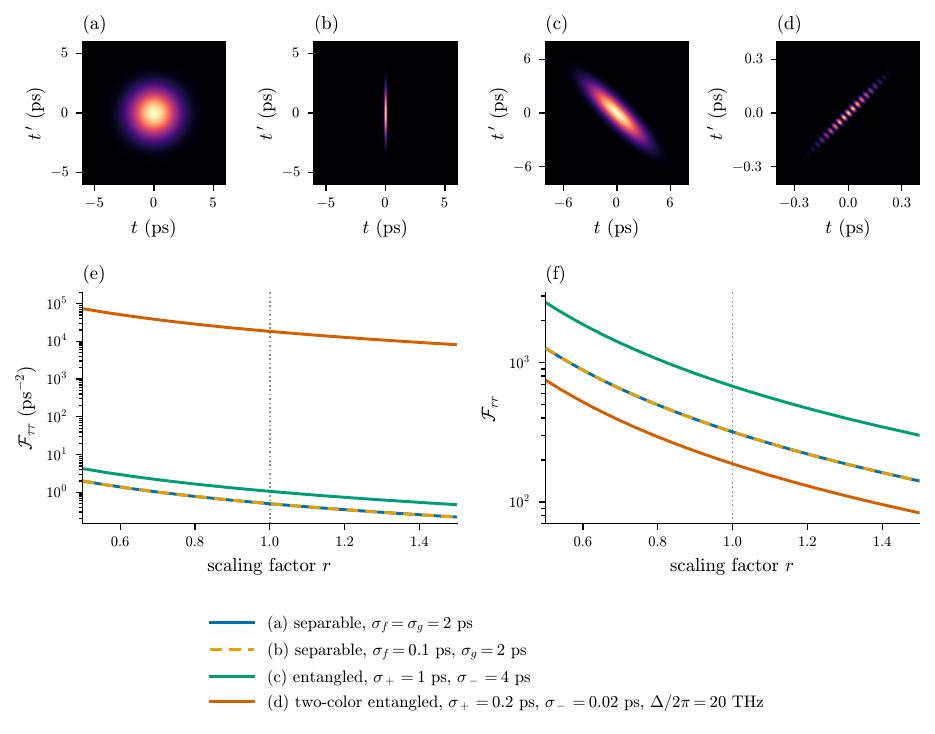}
\caption{Quantum Fisher information for four two-photon states, all with central frequency
$f_0=1$~THz ($\omega_0=2\pi$~rad\,ps$^{-1}$), measured from the reference frequency. Top
row: joint temporal intensity
$|\JTA(t,t')|^{2}$, normalized to its maximum, where $t'$ is the time of the scaled photon.
(a)~Separable state, Eq.~\eqref{eq:gauss}, with $\sigma_f=\sigma_g=2$~ps. (b)~Separable
state with $\sigma_f=0.1$~ps and $\sigma_g=2$~ps. (c)~Entangled state,
Eq.~\eqref{eq:phipm}, with $\sigma_+=1$~ps and $\sigma_-=4$~ps: the photons are
anticorrelated in time and correlated in frequency, with Schmidt number $\mathcal K=2.125$.
(d)~Two-color entangled state
$\JTA(t,t')\propto\varphi_-(t_-)\varphi_+(t_+)\cos(\Delta t_+/\sqrt2)$, a superposition of
both photons at $\omega_0+\Delta/2$ and both at $\omega_0-\Delta/2$, with $\sigma_+=0.2$~ps,
$\sigma_-=0.02$~ps and $\Delta/2\pi=20$~THz. Bottom row: (e)~$\Fq_{\tau\tau}$ and
(f)~$\Fq_{rr}$ as functions of the scaling factor; both are independent of $\tau$ and scale
as $1/r^{2}$. Curves (a)--(c) follow Eqs.~\eqref{eq:gaussQFI} and
\eqref{eq:Ftt-ent}--\eqref{eq:Frr-ent}; curve (d) is computed numerically from
Eq.~\eqref{eq:qfi-gen}, and agrees with
$\Fq_{\tau\tau}\simeq(\sigma_-^{-2}+\sigma_+^{-2}+\Delta^{2})/r^{2}$ for well-separated
bins, $\Delta\sigma_+\gg1$. Curves (a) and (b) coincide, since the QFIM depends only on the
single-photon amplitude $g(t)$ of the scaled photon, Eqs.~\eqref{eq:Ftt-sep}--\eqref{eq:Frr-sep}. At $r=1$,
$\Fq_{\tau\tau}=0.50$, $0.50$, $1.06$ and $1.83\times10^{4}$~ps$^{-2}$, and
$\Fq_{rr}\approx318$, $318$, $677$ and $188$ for (a)--(d), respectively. The incompatibility
measure of
Eq.~\eqref{eq:incompat}, independent of $r$, equals $0.997$, $0.997$, $0.47$ and $0.007$
for (a)--(d), respectively. At the dip, coincidence counting retrieves $14\%$ of the delay
QFI for (d), and $86\%$ for the state with one photon in each frequency bin,
$\JTA(t,t')\propto\varphi_-(t_-)\varphi_+(t_+)\cos(\Delta t_-/\sqrt2)$ with $\sigma_+=0.02$~ps
and $\sigma_-=0.2$~ps, which has the same QFIM.}
\label{fig:qfi-states}
\end{figure*}

For the separable Gaussian pair of Eq.~\eqref{eq:gauss}, the envelope is even and
$\Var(\hat t_2)=\sigma^{2}/2$, and Eqs.~\eqref{eq:Ftt-sep}--\eqref{eq:Frt-sep} give
\begin{equation}
\begin{aligned}
\Fq_{\tau\tau}&=\frac{2}{r^{2}\sigma^{2}},\\
\Fq_{rr}&=\frac{2\left(1+\omega_0^{2}\sigma^{2}\right)}{r^{2}},\\
\Fq_{r\tau}&=0 .
\end{aligned}
\label{eq:gaussQFI}
\end{equation}
The delay QFI depends only on the width $\sigma$, and the scaling QFI is dominated by
$\omega_0^{2}\sigma^{2}$, the squared central frequency in units of the spectral width
$1/\sigma$. At fixed $\omega_0$, $\sigma$ acts in opposite directions on the two diagonal
elements. Their product, $\Fq_{\tau\tau}\Fq_{rr}=4(\sigma^{-2}+\omega_0^{2})/r^{4}$, is
nevertheless not bounded from above: at fixed $\sigma$, increasing $\omega_0$ raises
$\Fq_{rr}$ without affecting $\Fq_{\tau\tau}$, at the cost of a larger incompatibility and of
a narrower range of scaling factors over which the HOM overlap of Eq.~\eqref{eq:SCexact}
remains appreciable. With
Eq.~\eqref{eq:uhlmann-gen}, the incompatibility measure of Eq.~\eqref{eq:incompat} reads
\begin{equation}
\mathcal R=\frac{|\omega_0|\sigma}{\sqrt{1+\omega_0^{2}\sigma^{2}}} ,
\label{eq:incompat-gauss}
\end{equation}
which is close to unity as soon as the central frequency greatly exceeds the spectral
width, $\omega_0\sigma\gg1$. The elements of Eq.~\eqref{eq:gaussQFI} are shown as functions
of $r$ in
Figs.~\ref{fig:qfi-states}(e) and~\ref{fig:qfi-states}(f) for two separable states that
differ only by the amplitude of the unscaled photon, Figs.~\ref{fig:qfi-states}(a)
and~\ref{fig:qfi-states}(b).

% ---------------------------------------------------------------------
% ---------------------------------------------------------------------

\begin{figure*}[t]
\centering
\includegraphics[width=\textwidth]{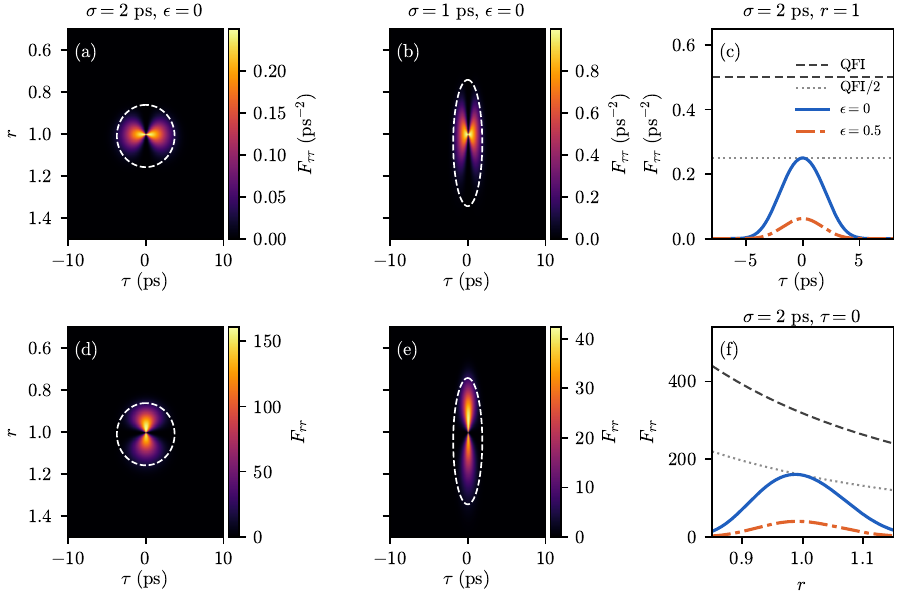}
\caption{Diagonal elements of the FIM of coincidence counting, Eq.~\eqref{eq:CFI}, for the
separable Gaussian state of Eq.~\eqref{eq:gauss} with $f_0=1$~THz. Top row,
$\Fc_{\tau\tau}$; bottom row, $\Fc_{rr}$. (a),(d)~$\sigma=2$~ps and (b),(e)~$\sigma=1$~ps,
without loss. The dashed contours mark $\SC(\tau,r)=0.18$. (c)~Cut of $\Fc_{\tau\tau}$ along
$r=1$ and (f)~cut of $\Fc_{rr}$ along $\tau=0$ for $\sigma=2$~ps, without loss ($\varepsilon=0$)
and with $\varepsilon=0.5$, compared with the QFI of Eq.~\eqref{eq:gaussQFI} (dashed) and with its
half (dotted). Without loss, the information reaches one half of the QFI at the dip,
Eq.~\eqref{eq:CFIlimit}; along $\tau=0$, its maximum lies at $r\simeq0.988$, $1.2\%$ above
Eq.~\eqref{eq:CFIlimit}, since the QFI grows as $1/r^{2}$, and remains below one half of the
QFI, Appendix~\ref{app:fisher-cc}.
At $\varepsilon=0.5$ and $r=1$, the ratio to the lossless information falls from $0.25$ at the dip
to $0.21$ at $\tau=\sigma$. Along $\tau=0$ and without loss, the fraction
$\Fc_{rr}/\Fq_{rr}$ of the scaling QFI falls from $0.50$ at $r=1$ to $0.18$ at $r=0.9$ and
$1.6\times10^{-3}$ at $r=0.8$. For a dip of visibility $V=0.99$ ($0.95$),
Sec.~\ref{sec:visibility}, the maxima of the cuts (c) and (f) fall to
$0.81$ ($0.61$) and $0.87$ ($0.68$) of the values of Eq.~\eqref{eq:CFIlimit}, and move to
$|\tau|\simeq0.43\,\sigma$ ($0.62\,\sigma$) and, for the larger of the two maxima
along $r$, $r\simeq0.96$ ($0.95$).}
\label{fig:cfi}
\end{figure*}

Figure~\ref{fig:cfi} shows the diagonal elements of the FIM of coincidence counting,
Eq.~\eqref{eq:CFI}, over the $(\tau,r)$ plane for the separable Gaussian pair of
Eq.~\eqref{eq:gauss}, for $\sigma=2$~ps in Figs.~\ref{fig:cfi}(a)
and~\ref{fig:cfi}(d) and for $\sigma=1$~ps in Figs.~\ref{fig:cfi}(b) and~\ref{fig:cfi}(e).
The scaling factor is varied over $0.5\le r\le1.5$, well within the magnifications
demonstrated with time lenses, a range that contains the whole region in which
$\SC(\tau,r)$, and hence the information delivered by coincidence counting, is
non-negligible. Halving $\sigma$ increases $\Fc_{\tau\tau}$ by a
factor of four, reduces $\Fc_{rr}$ by a similar factor and widens the informative region
along $r$, as expected from Eqs.~\eqref{eq:gaussQFI} and~\eqref{eq:SCexact}. The cuts of
Figs.~\ref{fig:cfi}(c) and~\ref{fig:cfi}(f), along $r=1$ and $\tau=0$, compare this
information with the QFI and show the effect of loss, which reduces both elements
everywhere.

% ---------------------------------------------------------------------
% ---------------------------------------------------------------------

For the separable Gaussian pair of Eq.~\eqref{eq:gauss}, expanding Eq.~\eqref{eq:CFI} at
$\varepsilon=0$ about $(\tau,r)=(0,1)$ along each axis, with the other parameter at its dip
value, shows that the diagonal elements of the FIM tend to
\begin{equation}
\Fc_{\tau\tau}\to\frac{1}{\sigma^{2}},\quad
\Fc_{rr}\to 1+\omega_0^{2}\sigma^{2},
\label{eq:CFIlimit}
\end{equation}
one half of Eq.~\eqref{eq:gaussQFI} at $r=1$, as expected from Eq.~\eqref{eq:split} for a
separable pair of identical photons and as shown by the cuts of Figs.~\ref{fig:cfi}(c)
and~\ref{fig:cfi}(f).

Away from the origin $(\tau,r)=(0,1)$, the information delivered by coincidence counting
decreases, which limits the dynamic range of the measurement. Although the QFI grows as
$1/r^{2}$, the FIM of Eq.~\eqref{eq:CFI} is controlled by $\partial_i\SC(\tau,r)$, and
Eq.~\eqref{eq:SCexact} shows that the whole surface is suppressed by the factor
$\exp[-\omega_0^{2}\sigma^{2}(r-1)^{2}/(1+r^{2})]$ away from $r=1$. The useful operating
range is therefore a band $|r-1|\lesssim1/(\omega_0\sigma)$ around unity, as visible in
Figs.~\ref{fig:cfi}(d) and~\ref{fig:cfi}(e). The delay is subject to the same limitation,
with an informative band $|\tau|\lesssim\sigma$. In both cases, the width of the band is of
the order of $1/\sqrt{\Fq_{ii}}$, the single-shot resolution. For a separable pair of
identical photons, $\SC(\tau,r)$ is the fidelity between the scaled and delayed photon and
the unscaled one, which decays on the scale set by the QFI itself. A large scaling sensitivity, obtained from a
large central frequency, thus comes with a narrow band of scaling factors, and the shift
$\omega_0(1/r-1)$ of the central frequency must be accommodated by the temporal aperture and
the modulation depth of the time lens. In the Doppler setting,
where $\omega_0$ is the optical frequency, $\omega_0\sigma$ is of order $10^{3}$ for
picosecond photons at telecommunication wavelengths: the scaling sensitivity is much larger
than for the states of Fig.~\ref{fig:qfi-states}, while the band accessible to coincidence
counting narrows to $|r-1|\lesssim10^{-3}$. The scaling is then detected almost entirely
through the displacement of the central frequency, Sec.~\ref{sec:qfi}. The dilation produced by
a target of radial velocity $v$, $|r-1|\simeq2|v|/c$, where $c$ is the speed of light, lies well
within this band for realistic velocities, but far below the single-shot resolution, and its
estimation calls for many photons.

\subsubsection{Entangled pairs}
\label{sec:qfi-ent}

For the entangled amplitude of Eqs.~\eqref{eq:collective}--\eqref{eq:phipm}, the reduced
state of the scaled photon is mixed, with the marginal spectral variance
$\Var(\hat\omega_2)=\Omega^{2}$, where $\Omega^{2}=(\sigma_-^{-2}+\sigma_+^{-2})/4$, and
$\braket{\hat t_2^{2}}=(\sigma_-^{2}+\sigma_+^{2})/4$. The same calculation gives
\begin{align}
\Fq_{\tau\tau}&=\frac{1}{r^{2}}\left(\frac{1}{\sigma_-^{2}}+\frac{1}{\sigma_+^{2}}\right),
\label{eq:Ftt-ent}\\
\Fq_{rr}&=\frac{1}{r^{2}}\left[
\frac{\sigma_-^{4}+6\sigma_-^{2}\sigma_+^{2}+\sigma_+^{4}}{4\sigma_-^{2}\sigma_+^{2}}
+\omega_0^{2}\left(\sigma_-^{2}+\sigma_+^{2}\right)\right],
\label{eq:Frr-ent}
\end{align}
while $\Fq_{r\tau}=0$. Setting $\sigma_-=\sigma_+=\sigma$ recovers Eq.~\eqref{eq:gaussQFI}.
Equation~\eqref{eq:Frr-ent} can be written as
$\Fq_{rr}=\bigl[1+4\braket{\hat t_2^{2}}\braket{\hat\omega_2^{2}}\bigr]/r^{2}$ in terms of the
marginal second moments, a form specific to this Gaussian reduced state, which is centered
in time and has no time--frequency correlation. With the Schmidt number
$\mathcal K=\tfrac12(\sigma_+/\sigma_-+\sigma_-/\sigma_+)$, the Gaussian widths satisfy
$(\sigma_-^{2}+\sigma_+^{2})\,\Omega^{2}=\mathcal K^{2}$, and Eq.~\eqref{eq:Frr-ent} also reads
\begin{equation}
\Fq_{rr}=\frac{1}{r^{2}}\left[1+\mathcal K^{2}\left(1+\frac{\omega_0^{2}}{\Omega^{2}}\right)\right].
\label{eq:Frr-K}
\end{equation}
At fixed marginal bandwidth, the scaling QFI grows with $\mathcal K^{2}$, through the longer
duration of the mixed reduced state of the scaled photon. Inserting Eqs.~\eqref{eq:Ftt-ent}
and~\eqref{eq:Frr-ent} into Eq.~\eqref{eq:incompat} gives $\mathcal R\simeq1/\mathcal K$ for
$\omega_0\sigma_\pm\gg1$: spectral entanglement reduces the incompatibility.

Figure~\ref{fig:qfi-states} compares the QFIM elements of the separable and entangled
states, which share the same central frequency. Since $\Fq_{\tau\tau}=4\Var(\hat\omega_2)/r^{2}$, the delay
sensitivity can be raised either by shortening the envelope or by spreading the spectrum of
the scaled photon over two frequency bins~\cite{lu_frequency-bin_2023}, as for the two-color
state of Fig.~\ref{fig:qfi-states}(d), whose reduced state is a mixture of the two bins. The
latter increases the spectral variance of the scaled photon by $\Delta^{2}/4$, where
$\Delta$ is the separation between the bins, without further shortening the envelope. Since
this spectral variance then exceeds the squared central
frequency, the two-color state also lowers $\mathcal R$ far below the separable value.
Spectral engineering of the scaled photon thus brings the Holevo bound close to the SLD
bound.

For the entangled amplitude, the variances of the relative and collective generators read, at
$r=1$,
\begin{equation}
\begin{aligned}
\Var(\hat\omega_1\pm\hat\omega_2)&=1/\sigma_\pm^{2},\\
\Var(\hat K_1+\hat K_2)&=1+\omega_0^{2}\sigma_+^{2},\\
\Var(\hat K_1-\hat K_2)&=\tfrac12+\tfrac14\bigl(\sigma_+^{2}/\sigma_-^{2}
+\sigma_-^{2}/\sigma_+^{2}\bigr)+\omega_0^{2}\sigma_-^{2},
\end{aligned}
\label{eq:split-ent}
\end{equation}
where the first line refers to the delay and the last two lines to the scaling.
Coincidence counting thus captures the fraction $\sigma_+^{2}/(\sigma_+^{2}+\sigma_-^{2})$
of the delay QFI, which tends to unity for frequency-anticorrelated pairs
($\sigma_+\gg\sigma_-$). When the terms proportional to $\omega_0^{2}$ dominate, the
captured fraction of the scaling QFI is approximately
$\sigma_-^{2}/(\sigma_+^{2}+\sigma_-^{2})$, which tends to zero in the same limit. Spectral
correlations distribute the QFI, which is set by the reduced state of the scaled
photon, between the relative and collective generators, and thereby decide which parameter
coincidence counting reads out. The two accessible fractions sum
approximately to one: frequency anticorrelation favors the delay at the expense of the
scaling, and frequency correlation does the opposite.

The two-color state of Fig.~\ref{fig:qfi-states}(d) shows that this distribution also
decides whether a broad spectrum benefits coincidence counting. Both photons of this state
occupy the same frequency bin, and the separation $\Delta$ enters the collective generator
$\hat\omega_1+\hat\omega_2$, to which coincidence counting is insensitive. When the two photons
occupy different bins, as in HOM interferometry on a biphoton beat note~\cite{Chen_2019},
$\Delta$ enters instead the relative generator $\hat\omega_1-\hat\omega_2$: the state
$\JTA(t,t')\propto\varphi_-(t_-)\varphi_+(t_+)\cos(\Delta t_-/\sqrt2)$, with the widths
$\sigma_+$ and $\sigma_-$ of Fig.~\ref{fig:qfi-states}(d) exchanged, has the same QFIM, but
coincidence counting then retrieves most of the delay QFI instead of a small fraction, as given
in the caption of Fig.~\ref{fig:qfi-states}.

% =====================================================================
\section{Quantum advantage of photon pairs}
\label{sec:advantage}
% =====================================================================

This section compares photon pairs with classical light under identical detection, in two
situations that differ only by the availability of an optical phase reference. With a
stabilized phase, a classical field locked to a dark fringe reproduces the unit visibility
of the two-photon dip, reaches the same information per photon as a separable pair at its
bottom, and exceeds the separable pair elsewhere.
Without a phase reference, photon pairs outperform every classical state of light throughout
the dip region. Entangled pairs exceed the locked classical field at the dip by up to a
factor of two for the parameter favored by their spectral correlations.

% ---------------------------------------------------------------------
\begin{figure*}[t]
\centering
\includegraphics[width=\textwidth]{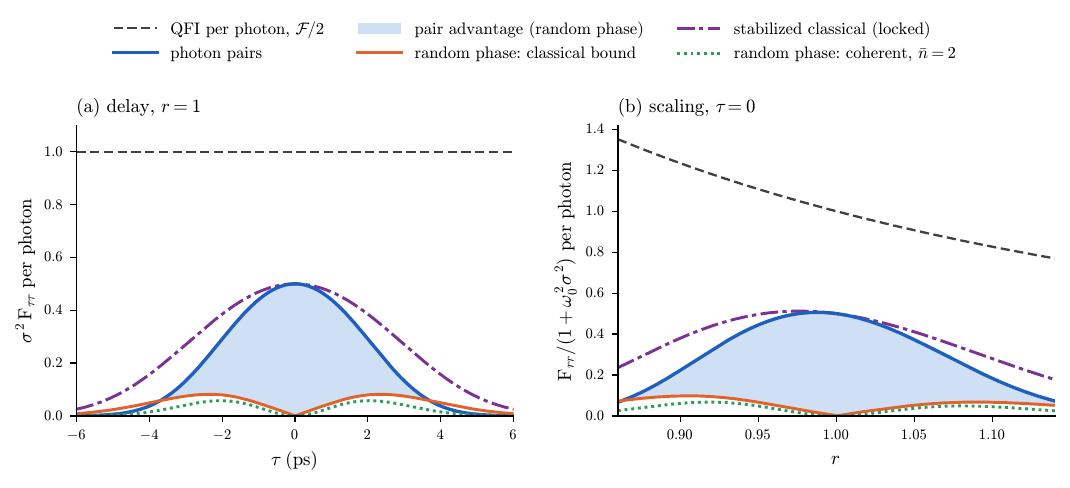}
\caption{Photon pairs versus classical light, per photon, for the Gaussian family with
$\sigma=2$~ps and $f_0=1$~THz, detected by non-time-resolved photon counting. (a)~Fisher
information on the delay at $r=1$ and (b)~on the scaling at $\tau=0$, normalized by the
QFI per photon of a separable pair at $r=1$, which therefore equals unity (dashed line,
shared by separable pairs and phase-randomized classical light), for photon pairs, Eq.~\eqref{eq:Qs}; for a
classical field locked to the dark fringe, Eq.~\eqref{eq:FIlock}; and, for a uniformly
random relative phase, for the classical bound of Eq.~\eqref{eq:Cs}, valid for any classical
state of light in the same mode, and for a coherent state with $\bar n=2$, the photon number
of a pair. Shading marks the advantage of pairs over random-phase classical light. Comparing
the maxima of the curves, pairs extract $6.1$ (delay) and $5.2$ (scaling) times more
information per photon than the random-phase bound, and $8.7$ and $7.5$ times more than the
coherent state with $\bar n=2$. Pairs outperform the random-phase bound wherever
$\SC(\tau,r)>S^{*}=0.18$. For a mode mismatch common to both inputs, of dip visibility
$V=0.99$, $0.95$ and $0.9$, the advantage over the random-phase bound at the dip saturates at
$35$, $15$ and $10$, respectively. With a slowly drifting relative phase tracked from the
counts of successive shots, the threshold rises to $0.30$, the advantages fall to $3.4$ (delay)
and $2.9$ (scaling), and the saturated values to $11$, $5.3$ and $3.9$.}
\label{fig:quantum-classical}
\end{figure*}
% ---------------------------------------------------------------------

\subsection{Conditions of the comparison}
\label{sec:adv-rules}

The comparison is carried out at equal resources and under identical detection. The photon
pair is taken separable, with both photons in the same temporal mode,
$\JTA(t,t')=g(t)\,g(t')$, and a classical field of coherent amplitude
$\alpha(t)=\sqrt{\bar n}\,g(t)$, with mean photon number $\bar n$, can then occupy the same
mode. The resource is the number of photons sent into the interferometer, and the
information is compared per photon, \textit{i.e.}, $\Fc/2$ for a pair and $\Fc/\bar n$ for classical
light. The pair is an ideal two-photon state emitted on demand. A source based on spontaneous
parametric down-conversion emits pairs at random times, with multi-pair contributions that
lower the visibility of the dip; the comparison therefore gives the advantage of an ideal
pair source. Both inputs are detected with unit efficiency by non-time-resolved photon
counting in ports 3 and 4, with photon-number resolution granted to the classical input, which can only increase its
information. Two situations are distinguished. In the first, the relative phase $\phi$ is
actively stabilized to the set point $\phi'$. In the second, $\phi$ is
uniformly distributed and redrawn independently at each shot, which corresponds to the usual operating
conditions of HOM interferometry, Sec.~\ref{sec:classical}. A partially stabilized phase
lies between these two limits.

In both situations, the outcome probabilities depend on the delay and the scaling only
through the overlap of the mode with its scaled and delayed copy. For the separable pair,
Eq.~\eqref{eq:Pc-shear} involves the modulus of this overlap,
\begin{equation}
s(\tau,r)\equiv\sqrt{\SC(\tau,r)}=\bigl|\braket{g|\D(\tau)\hat S(r)|g}\bigr| .
\label{eq:s-def}
\end{equation}
For classical light in the mode $g(t)$, the overlap of Eq.~\eqref{eq:SE} is
$\SE(\tau,r)=\braket{g|\D(\tau)\hat S(r)|g}$, whose modulus is $|\SE(\tau,r)|=s(\tau,r)$. The
mean photon numbers in the two ports follow from Eq.~\eqref{eq:I34} with $A\to\bar n$,
$\bar I_{3,4}=\bar n[1\pm m(\tau,r,\phi)]/2$, with
$m(\tau,r,\phi)=s(\tau,r)\cos[\phi-\arg\SE(\tau,r)]$. When the outcome probabilities depend
on $(\tau,r)$ through $s(\tau,r)$ alone, the chain rule
factorizes the FIM per photon as $Q(s)\,\partial_is\,\partial_js$. The information factor
$Q(s)$ is the Fisher information that the outcome distribution would carry on $s$ taken as a
parameter, and $\partial_is\,\partial_js$ is common to all inputs. The comparison of two
inputs thus reduces to that of their information factors, and applies equally to $\tau$, to
$r$ and to any combination of them.

For photon pairs, inserting $\SC(\tau,r)=s^{2}(\tau,r)$ into Eq.~\eqref{eq:CFI} at
$\varepsilon=0$ and dividing by two gives the FIM per photon,
\begin{equation}
\frac{\Fc^{\rm pair}_{ij}(\tau,r)}{2}=Q_{\rm pair}(s)\,\partial_is\,\partial_js,
\label{eq:Qs}
\end{equation}
with the information factor
\begin{equation}
Q_{\rm pair}(s)=\frac{2s^{2}}{1-s^{4}} .
\label{eq:Qpair}
\end{equation}
Near the dip, $Q_{\rm pair}(s)\simeq1/[2(1-s)]$ diverges, whereas $(\partial_is)^{2}$
vanishes as $1-s$: the information on $\tau$ and $r$ remains finite. Writing
$s\simeq1-\kappa\,\theta^{2}$ along any direction $\theta$ of the parameter plane, the
information per photon at the dip equals $2\kappa$.

\subsection{Phase-stabilized classical light}
\label{sec:adv-locked}

With a stabilized phase $\phi'$, the photon counts of a coherent state in ports 3 and 4 are
independent Poisson variables, Sec.~\ref{sec:classical}, and their FIM, derived in
Appendix~\ref{app:coherent-fisher}, reads
\begin{equation}
\Fc_{ij}(\tau,r)=\frac{\bar n}{1-m^{2}(\tau,r,\phi')}\,\partial_i m(\tau,r,\phi')\,
\partial_j m(\tau,r,\phi') .
\label{eq:FIclassical}
\end{equation}
This information grows linearly with the mean photon number and, like Eq.~\eqref{eq:CFI},
has rank one at a fixed setting. The set point considered first is the dark fringe: the
phase is locked to the argument of the overlap, $\phi'=\arg\SE(\tau,r)$, which gives
$m(\tau,r,\phi')=s(\tau,r)$ and $\bar I_{3,4}=\bar n[1\pm s(\tau,r)]/2$. Port~4 then becomes
dark at $(\tau,r)=(0,1)$, and the first-order signal has unit visibility, like the
two-photon dip. This first-order signal appears, however, in the intensity of a single port,
while the coincidences remain uncorrelated, as in case~(i) of Sec.~\ref{sec:classical}. The
classical dip is also wider, since the classical intensity follows $1-s$ and the coincidence
probability $1-s^{2}$; for the Gaussian family, the classical dip is $\sqrt2$ times wider
along $\tau$. With $m=s$,
Eq.~\eqref{eq:FIclassical} gives the FIM per photon of the locked classical field,
\begin{equation}
\frac{\Fc^{\rm lock}_{ij}(\tau,r)}{\bar n}=Q_{\rm lock}(s)\,\partial_is\,\partial_js,
\label{eq:FIlock}
\end{equation}
with the information factor
\begin{equation}
Q_{\rm lock}(s)=\frac{1}{1-s^{2}} .
\label{eq:Qlock}
\end{equation}
The ratio $Q_{\rm pair}(s)/Q_{\rm lock}(s)=2s^{2}/(1+s^{2})$ is smaller than unity except at
the dip, where the information per photon of both inputs tends to $2\kappa$, whatever the mode
$g(t)$. For the Gaussian family, this information per photon at the dip is $1/(2\sigma^{2})$
for the delay at $r=1$ and $(1+\omega_0^{2}\sigma^{2})/2$ for the scaling at $\tau=0$, \textit{i.e.},
Eq.~\eqref{eq:CFIlimit} divided by the two photons of the pair. A classical field locked to
the dark fringe thus reaches the same Cram\'er--Rao bound per photon as a separable pair at
the dip, and a lower one elsewhere, as shown by the dash-dotted curves of
Figs.~\ref{fig:quantum-classical}(a) and~\ref{fig:quantum-classical}(b).

Locking to the dark fringe has two limitations. First, the set point $\arg\SE(\tau,r)$
depends on the parameters, and locking to the dark fringe therefore presupposes a prior
estimate and a feedback loop, as does any dark-fringe measurement; operating the pair at the dip involves the same assumption.
For the scaling at $\tau=0$, the overlap of the Gaussian family is real and positive, and the
dark fringe is reached with the fixed set point $\phi'=0$. Second, the dark fringe is not the
best set point for the delay. A set point held constant while $\tau$ varies exploits the
carrier fringes of $m(\tau,r,\phi')$, whose phase varies as $\omega_0\tau$, since
$\SE(\tau,1)=e^{i\omega_0\tau}e^{-\tau^{2}/4\sigma^{2}}$ for the Gaussian family, and yields
an information per photon of order $\omega_0^{2}$. A phase reference thus gives classical
light
access to more information than the pair: the QFI per photon of a coherent state with a
stabilized phase, $2\braket{\hat G_2^{2}}$, exceeds that of a separable pair,
$2\Var(\hat G_2)$, by the carrier term $2\braket{\hat G_2}^{2}$, as derived in
Appendix~\ref{app:qfi-classical}. This excess vanishes for the scaling of a pulse centered
at $t=0$, for which $\braket{\hat K_2}=0$. For the delay, the phase imprinted at the
reference frequency is absorbed into $\phi$ in the model; in practice, the fringes are set by
the absolute optical frequency, and their contribution lies far above the envelope term.

\subsection{Random-phase classical light}
\label{sec:adv-random}

When the relative phase is uniformly random, $\arg\SE(\tau,r)$ is absorbed into $\phi$ and
$m(\tau,r,\phi)=s(\tau,r)\cos\phi$, and the mean counts, averaged over $\phi$, no longer
depend on the parameters. The total count $n_{\rm tot}=n_3+n_4$ is Poissonian with mean
$\bar n$ and carries no information. Conditioned on $n_{\rm tot}=n$ and $\phi$, the count
$n_3$ is binomial with probability $p_\phi=(1+s\cos\phi)/2$, and since $\phi$ is unknown,
this distribution is averaged over $\phi$. Denoting by $F_n(s)$ the information factor of
this phase-averaged binomial distribution, given in Appendix~\ref{app:counting-random},
Eq.~\eqref{eq:IN}, the FIM of a coherent state reads
\begin{equation}
\Fc^{\rm coh}_{ij}(\tau,r)=\bar F(\bar n,s)\,\partial_is\,\partial_js,
\label{eq:FIcoh}
\end{equation}
where the factor is averaged over the Poisson distribution of the total count,
\begin{equation}
\bar F(\bar n,s)=\sum_{n}e^{-\bar n}\frac{\bar n^{n}}{n!}\,F_n(s).
\label{eq:Jns}
\end{equation}
Any classical state of the mode $g(t)$ has a non-negative Glauber--Sudarshan $P$ function and
is therefore a mixture of coherent states, here with random phase and distributed mean
photon number. The Fisher information is convex, so the information of the mixture cannot
exceed the average information of its components. Optimizing over the mean photon number
then bounds the FIM per photon of every classical state with a uniformly random relative
phase, as detailed in Appendix~\ref{app:bound},
\begin{equation}
\frac{\Fc^{\rm cl}_{ij}(\tau,r)}{\bar n}\le Q_{\rm cl}(s)\,\partial_is\,\partial_js,
\label{eq:Cs}
\end{equation}
with the largest information factor of random-phase classical light
\begin{equation}
Q_{\rm cl}(s)=\max_{\bar n}\frac{\bar F(\bar n,s)}{\bar n} .
\label{eq:Qcl}
\end{equation}
The same argument, applied with a stabilized phase, extends Eq.~\eqref{eq:FIlock} to every
classical state of the mode, since the information of a coherent state locked to the dark
fringe grows linearly with its mean photon number.
At the level of the QFI, phase randomization removes any difference between the two
resources: a phase-randomized coherent state is a Poissonian mixture of states with $n$
photons in the transformed mode, and its QFI per photon equals that of a separable pair,
$2\Var(\hat G_2)$, as derived in Appendix~\ref{app:qfi-classical}. Any difference
arises from the accessibility of the information to photon counting.

Two-photon events show where the pair gains. Restricted to $n_{\rm tot}=2$, classical light
gives a coincidence probability $(1-s^{2}/2)/2$, \textit{i.e.}, a dip of visibility $1/2$, with the
bounded information factor $F_2(s)=s^{2}/(1-s^{4}/4)$. A photon pair gives $(1-s^{2})/2$, a
dip of unit visibility, with the factor $4s^{2}/(1-s^{4})$, whose divergence at the dip
compensates the vanishing of $(\partial_is)^{2}$. Classical light of higher mean photon
number performs better, since the intensity imbalance $n_3-n_4$ depends on $s|\cos\phi|$ in
each shot, but this improvement saturates. Near the dip, the optimum of Eq.~\eqref{eq:Qcl} is
$Q_{\rm cl}(s)\simeq0.20\,(1-s)^{-1/2}$, reached for $\bar n\simeq1.2/(1-s)$. This factor
diverges more slowly than $Q_{\rm pair}(s)$: the classical information per photon on
$\tau$ and $r$ therefore vanishes at the dip, where that of the pair is largest. Far from the dip,
$Q_{\rm cl}(s)\simeq0.34$ for $\bar n\simeq3.6/s^{2}$, which exceeds
$Q_{\rm pair}(s)\simeq2s^{2}$. Separable photon pairs have an advantage wherever
the scalogram $\SC(\tau,r)$ exceeds a threshold value $S^{*}$, defined by $Q_{\rm pair}(s)=Q_{\rm cl}(s)$ at
$s=\sqrt{S^{*}}$. Without a phase reference, the first-order signal averages out, and
classical light must rely on intensity correlations, whose visibility is at most $1/2$.

The phase has been taken independent from shot to shot. A phase that drifts slowly,
Sec.~\ref{sec:classical}, can instead be followed from the counts of successive shots. Such
tracking leaves $\arg\SE(\tau,r)$ inaccessible and reveals at best, in each shot, the phase
$\phi$ of $m(\tau,r,\phi)=s(\tau,r)\cos\phi$. The information factor then rises at most to the
average of the factor of Eq.~\eqref{eq:FIclassical} at fixed phase,
$\langle\cos^{2}\phi/(1-s^{2}\cos^{2}\phi)\rangle_\phi=[(1-s^{2})^{-1/2}-1]/s^{2}$, which also
diverges more slowly than $Q_{\rm pair}(s)$: the classical information per photon still
vanishes at the dip, and photon pairs keep an advantage there, above a higher threshold.

\subsection{Comparison for Gaussian spectral amplitudes}
\label{sec:adv-gauss}

Figure~\ref{fig:quantum-classical} summarizes the comparison for the Gaussian family, with
the delay at $r=1$ in Fig.~\ref{fig:quantum-classical}(a) and the scaling at $\tau=0$ in
Fig.~\ref{fig:quantum-classical}(b). The pair information reaches one half of the QFI at
the dip, where the locked classical field reaches the same value. The random-phase classical
information vanishes at the same point and peaks on the flanks, well below the pair
throughout the shaded region. The threshold $S^{*}$ corresponds to the dashed contours of
Fig.~\ref{fig:cfi}, inside which photon pairs outperform every random-phase classical
state.

A mode mismatch that affects both inputs in the same way, such as a spatial or polarization
mismatch between the arms, multiplies $s(\tau,r)$ by $\sqrt V$, where
$V$ is the visibility of the two-photon dip, Sec.~\ref{sec:visibility}. At the dip, $s$ then
reaches $\sqrt V$ instead of unity, \textit{i.e.}, $\SC(\tau,r)$ reaches $V$, and the advantage over
random-phase classical light no longer diverges but saturates at the value of
$Q_{\rm pair}(s)/Q_{\rm cl}(s)$ at $s=\sqrt V$. Imperfections specific to the pair source,
such as multi-pair emission, lower the visibility of the pair only and reduce the advantage
further.

\subsection{Comparison for entangled photon pairs}
\label{sec:adv-ent}

For an entangled pair, no classical field occupies the same temporal mode as the photons,
whose reduced states are mixed. The comparison is then made at equal QFI per photon: for
the delay, the classical field is taken with the marginal spectral variance of the scaled
photon, on which the QFI of Eq.~\eqref{eq:Ftt-ent} depends; for the scaling, with the same
variance of the dilation generator. At the dip, the locked classical field retrieves one
half of the QFI per photon of a pair, $2\Var(\hat G_2)$, as a separable pair does, Sec.~\ref{sec:accessible}, whereas the
entangled pair retrieves the fractions of the QFI obtained in Sec.~\ref{sec:qfi-ent}. The
ratio of the information per photon of the entangled pair to that of the locked classical
field is therefore twice this fraction. This factor tends to two for the delay with
frequency-anticorrelated pairs, $\sigma_+\gg\sigma_-$, and for the scaling with
frequency-correlated pairs, $\sigma_-\gg\sigma_+$: coincidence counting then retrieves the
whole QFI. Since the two accessible fractions sum approximately to one, the other parameter
is read out less efficiently than with the locked classical field.

This gain requires no phase reference. For the scaling at $\tau=0$, the dark fringe is
reached with a fixed set point, and frequency-correlated pairs exceed the phase-stabilized
classical field under the same non-time-resolved detection; with unconstrained detection, a
coherent state with a stabilized phase reaches its own QFI per photon,
$2\braket{\hat K_2^{2}}$, which equals $2\Var(\hat K_2)$ for a pulse centered at $t=0$. For the
delay, a fixed set point gives access to carrier fringes,
Sec.~\ref{sec:adv-locked}, and the gain of frequency-anticorrelated pairs concerns the
envelope information only. Without a phase reference, the information per photon of
classical light vanishes at the dip whatever its mode, Sec.~\ref{sec:adv-random}, whereas that of
an entangled pair is largest there: entangled pairs also outperform every random-phase classical
state near the dip.

\subsection{Discussion}
\label{sec:adv-discussion}

The advantage of photon pairs therefore rests on the constraints of
Sec.~\ref{sec:adv-rules}. With unconstrained detection, for instance time-resolved and
referenced to the source, phase-randomized classical light has the same QFI per photon as
the pair. With an optical phase reference, a locked classical field reaches the same
precision as a separable pair at the dip, and a fixed set point gives access to carrier
fringes that exceed this precision. The signal $\SC(\tau,r)$ of photon pairs is insensitive
to the optical phase and to the fluctuations of this phase, and, for frequency-anticorrelated
pairs, the two-photon signal benefits from the cancellation of even-order
dispersion~\cite{steinberg_dispersion_1992,abouraddy_quantum_2002}. In the regime in which
HOM interferometry is used---slow detectors and no phase stabilization---photon pairs provide
an advantage, and the contour $\SC(\tau,r)=S^{*}$ delimits the region where this advantage
is available.

These conclusions parallel earlier analyses of dispersion cancellation, another hallmark of
two-photon interference. When the two beams are recombined before detection, as in a HOM
interferometer, classical light reproduces the signature of entangled photons:
chirped-pulse interferometry yields a HOM-like dip with automatic dispersion
cancellation~\cite{kaltenbaek_quantum-inspired_2008}, and pairs of classical laser pulses
detected by second-harmonic generation reproduce the dispersion cancellation observed with
energy--time entangled photons, with a far brighter signal~\cite{prevedel_classical_2011}.
The phase-locked classical field of Sec.~\ref{sec:adv-locked} is the metrological
counterpart of these classical analogues. Conversely, in the debate on nonlocal dispersion
cancellation, classical phase-sensitive light reproduces the quantum signature with a
reduced contrast~\cite{shapiro_dispersion_2010}, but through intensity cross-correlations
whose physical origin differs entirely from the quantum one~\cite{franson_lack_2010}. The
same distinction holds for the classical coincidence dip of Sec.~\ref{sec:classical}. In
both contexts, quantum light is distinguished less by the signal produced than by the
resources that a classical emulation of this signal requires. For the delay--scaling
interferometer, this resource is an optical phase reference, used either with a feedback
loop holding the dark fringe or to switch the phase between two opposite values. Separable
photon pairs deliver the unit visibility and the precision of the dip without such a
reference, and
entangled pairs exceed this precision for the parameter favored by their spectral
correlations.

\section{Conclusion}
\label{sec:conclusion}
% =====================================================================

A generalization of Hong--Ou--Mandel interferometry has been introduced in which a delay and
a temporal scaling act on the same photon. For separable photons and for classical fields,
the coincidence probability samples the scalogram of the input field. For photon pairs with Gaussian spectral amplitudes, the QFIM
obtained in closed form is diagonal, with a delay sensitivity set by the bandwidth and a
scaling sensitivity set by the product of the duration and the central frequency of the
photons, measured from the frequency
left invariant by the scaling; for a central frequency large compared with the bandwidth,
the scaling is detected mainly through the displacement of the central frequency that
accompanies the dilation, while the mean Uhlmann curvature, proportional to the central
frequency, makes the two parameters incompatible. Spectral entanglement enters the QFI only
through the reduced state of the scaled photon, but determines, through the sign of the
spectral correlations, which of the two parameters coincidence counting reads out, while
entangled and two-color spectra reduce the incompatibility between the delay and the
scaling, the gain of two-color spectra being accessible to coincidence counting only when
the two photons occupy different frequency bins. For separable photons, coincidence
counting retrieves at most one half of the QFI, a value reached within a narrow band of scaling factors around unity,
whose width is inversely proportional to the central frequency. Classical light produces a
complete coincidence dip if and only if the relative phase takes two opposite values,
for classical fields and continuous-mode coherent states alike, and a classical field locked to a dark fringe
reaches the same information per photon as a separable photon pair at the dip. The
visibility and the precision of the two-photon dip of separable photons can therefore be
emulated classically, but only with an optical phase reference, used either to lock a dark
fringe or to switch the phase between two opposite values. For entangled pairs, coincidence counting retrieves up to the whole QFI for
the parameter favored by the spectral correlations, \textit{i.e.}, up to twice the information per
photon of a locked classical field with the same QFI per photon. In the absence of an optical phase
reference, the usual operating condition of HOM interferometry, separable photon pairs
extract more information per photon than any classical state of light in the same mode
wherever the scalogram exceeds a threshold value, an advantage that persists, above a
higher threshold, when a slowly drifting phase is tracked from the counts.

Further work includes the evaluation of the Holevo bound and of a measurement that attains
this bound, and the analysis of time-resolved detection. The low photon flux of the scheme and the
insensitivity of the two-photon signal to the optical phase make the delay--scaling
interferometer a candidate for non-invasive quantum-enhanced microscopy and
spectroscopy~\cite{taylor_quantum_2016,varnavski2022quantum,casacio_quantum-enhanced_2021}.

\begin{acknowledgments}
Marc Younes acknowledges funding from the French State, managed by Agence Nationale de la Recherche under the France 2030 program, and from the European Union through
NextGenerationEU, under the reference ANR-22-CMAS-0001 France 2030. Marc Younes also
acknowledges support from the PhD Track Quantix of the Graduate School of IP Paris. Eloi
Descamps acknowledges support from the R\'egion \^Ile-de-France in the framework of DIM
QuanTiP through the project SyQSP.
\end{acknowledgments}

\subsection*{AI Use Disclosure}
The artificial intelligence assistant Claude Opus 5.5 was used for checking spelling, typos and grammar, and for an independent check of the
derivations and of the numerical values. All scientific content, including the numerical results, was verified by the authors, who take full responsibility for the manuscript.

\appendix

% =====================================================================
\section{Time--frequency formalism}
\label{app:tf}
% =====================================================================

Photons are labeled by an auxiliary mode $a$, such as a spatial or polarization mode, and
$\hat a_a^\dagger(t)$ creates a photon at time $t$ in this mode, with
$\hat a_a(t)=(2\pi)^{-1/2}\int\dd\omega\,\hat a_a(\omega)\,e^{-i\omega t}$, the frequency
integral running over the whole real line in the narrowband
approximation~\cite{blow_continuum_1990}. The time and frequency operators of mode $a$ are
defined as
\begin{equation}
\begin{aligned}
\hat t_a&=\int\!\dd t\,t\,\hat a_a^\dagger(t)\hat a_a(t),\\
\hat\omega_a&=\int\!\dd\omega\,\omega\,\hat a_a^\dagger(\omega)\hat a_a(\omega),
\end{aligned}
\label{eq:tf-ops}
\end{equation}
with $\omega$ measured from the reference frequency. These operators obey
$[\hat\omega_a,\hat t_b]=i\hat N_a\delta_{a,b}$, where
$\hat N_a=\int\dd t\,\hat a_a^\dagger(t)\hat a_a(t)$ is the photon-number operator of mode
$a$, and the canonical commutation relation of Eq.~\eqref{eq:ccr} therefore holds in the
subspace
containing a single photon in mode $a$~\cite{fabre_time-frequency_2022,douce2016}. In this
subspace, $\hat t_a\ket{t}_a=t\ket{t}_a$ with $\ket{t}_a=\hat a_a^\dagger(t)\ket{0}$, and
$\hat\omega_a$ acts as $i\partial_t$ on temporal wave functions; a photon of central
frequency $\omega_0$ thus has a temporal amplitude proportional to $e^{-i\omega_0t}$ and the delay
$\D_a(\tau)$ maps $\psi(t)$ onto $\psi(t-\tau)$. The time scaling $\hat S_a(r)$ of
Eq.~\eqref{eq:dilgen} maps $\ket{t}_a$ onto $\sqrt r\,\ket{rt}_a$, and is formally a
squeezing operator in the time--frequency variables~\cite{moller_displaced_1996}.

% =====================================================================
\section{Implementation of a time scaling}
\label{app:timelens}
% =====================================================================

\begin{figure}[t]
\centering
\labelledgraphic{a}{0.55\columnwidth}{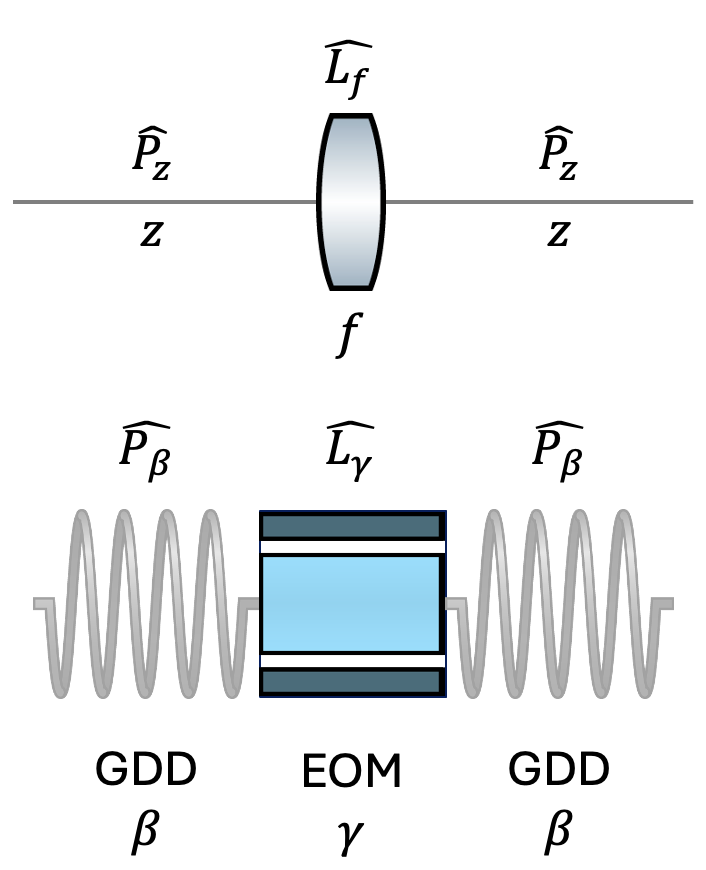}\\[4pt]
\labelledgraphic{b}{0.95\columnwidth}{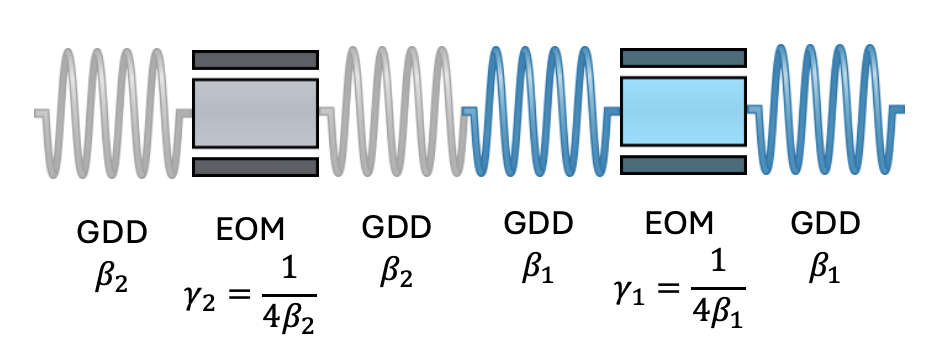}
\caption{(a)~Analogy between a spatial imaging system (propagation, lens, propagation) and a
time lens $\hat U_{\rm TL}$: propagation in a dispersive medium of GDD $\beta$, a quadratic
temporal phase of chirp rate $\gamma$ imposed by an EOM, and a second propagation.
(b)~Implementation of a time scaling with two concatenated time lenses, each at its focal
condition $\gamma_i=1/(4\beta_i)$; light propagates from left to right, and the scaling
factor is $r=-\gamma_2/\gamma_1=-\beta_1/\beta_2$, Eq.~\eqref{eq:r-twolens}.}
\label{fig:timelens}
\end{figure}

A time lens is the temporal analogue of a thin lens: dispersive propagation plays the role
of free-space diffraction, and a quadratic temporal phase imposed by an electro-optic
modulator (EOM) plays the role of the lens, as sketched in Fig.~\ref{fig:timelens}(a). The
dispersive propagation and the quadratic temporal phase are described by the elementary
unitaries
\begin{equation}
\hat P_\beta=e^{-i\beta\hat\omega^{2}},\quad
\hat L_\gamma=e^{-i\gamma\hat t^{2}},
\label{eq:elementary}
\end{equation}
where $\beta$ is the group-delay dispersion (GDD) accumulated in propagation and $\gamma$
the chirp rate of the modulator. With the commutation relation of Eq.~\eqref{eq:ccr}, they
act as
\begin{equation}
\begin{aligned}
\hat P_\beta^{\dagger}\hat t\,\hat P_\beta&=\hat t-2\beta\hat\omega, &
\hat P_\beta^{\dagger}\hat\omega\hat P_\beta&=\hat\omega,\\
\hat L_\gamma^{\dagger}\hat t\,\hat L_\gamma&=\hat t, &
\hat L_\gamma^{\dagger}\hat\omega\hat L_\gamma&=\hat\omega+2\gamma\hat t .
\end{aligned}
\label{eq:elementary-action}
\end{equation}
The scaling realized below acts about the time $t=0$ at which the modulator chirps are
centered and about the reference frequency of the dispersive elements, which fixes the origin
of $\omega$.

% ---------------------------------------------------------------------
% ---------------------------------------------------------------------

Consider two time lenses
$\hat U_{\rm TL}(\gamma_i)=\hat P_{\beta_i}\hat L_{\gamma_i}\hat P_{\beta_i}$, each operated
at its focal condition $\beta_i=1/(4\gamma_i)$. Each maps $\hat t\mapsto-\hat\omega/(2\gamma_i)$
and $\hat\omega\mapsto2\gamma_i\hat t$, \textit{i.e.}, each lens performs a time-to-frequency
Fourier transform. Applying first the lens of chirp rate $\gamma_2$ and then the lens of chirp rate
$\gamma_1$, as in Fig.~\ref{fig:timelens}(b), gives the unitary
\begin{equation}
\hat S=\hat P_{\beta_1}\hat L_{\gamma_1}\hat P_{\beta_1}\,
\hat P_{\beta_2}\hat L_{\gamma_2}\hat P_{\beta_2},
\label{eq:twolens}
\end{equation}
which satisfies $\hat S^{\dagger}\hat t\hat S=r\hat t$ and $\hat S^{\dagger}\hat\omega\hat S=\hat\omega/r$
with the scaling factor
\begin{equation}
r=-\frac{\gamma_2}{\gamma_1}=-\frac{\beta_1}{\beta_2},
\label{eq:r-twolens}
\end{equation}
without any further condition. This temporal telescope realizes a pure dilation, with no
residual chirp. A positive $r$ requires chirp rates, and hence focal GDDs, of opposite signs;
equal signs produce a time-reversed image ($r<0$). The two central dispersive elements
$\hat P_{\beta_1}$ and $\hat P_{\beta_2}$ combine into a single element of GDD
$\beta_1+\beta_2$.

% =====================================================================
\section{Coincidence probability and detection model}
\label{app:interf}
% =====================================================================

For the state $\ket{\psi(\tau,r)}$ of Eq.~\eqref{eq:psi}, the coincidence probability
$P_c(\tau,r)$ at the output of the HOM interferometer takes the form of
Eq.~\eqref{eq:Pc-shear}, where the overlap
$\SC(\tau,r)=\braket{\psi(\tau,r)|\hat\Pi_{\rm swap}|\psi(\tau,r)}$ is the expectation value
of the spatial-mode exchange operator $\hat\Pi_{\rm swap}$, which permutes the two
photons~\cite{descamps_time-frequency_2023,descamps_role_2026}. Evaluating this expectation
value with Eq.~\eqref{eq:psi} gives Eq.~\eqref{eq:SC-gen}.

For detectors that do not resolve photon number and a loss probability $\varepsilon$, the
outcomes are a coincidence, a click at port 3 only, a click at port 4 only, and no click.
When the photons exit through different ports, with probability $\tfrac12[1-\SC(\tau,r)]$,
the detectors click independently; when both exit through the same port, with probability
$\tfrac14[1+\SC(\tau,r)]$ for each port, that detector clicks unless both photons are lost.
The probabilities of the four outcomes are therefore
\begin{equation}
\begin{aligned}
p_{\rm cc}&=\frac{1}{2}(1-\varepsilon)^{2}\bigl[1-\SC(\tau,r)\bigr],\\
p_{3}=p_{4}&=\frac{1}{2}(1-\varepsilon)\varepsilon\bigl[1-\SC(\tau,r)\bigr]\\
&\quad+\frac14(1-\varepsilon^{2})\bigl[1+\SC(\tau,r)\bigr],\\
p_{0}&=\varepsilon^{2},
\end{aligned}
\label{eq:clicks}
\end{equation}
which sum to unity. For $\varepsilon=0$, the single-port outcomes are the bunching events.

% =====================================================================
\section{Classical fields: mode algebra}
\label{app:classical}
% =====================================================================

The input field $\mathcal E(t)$ is split; one copy is not modified, while the other is
scaled, delayed and phase shifted, and the two copies are recombined. The output fields are
\begin{equation}
\mathcal E_{3,4}(t,\tau,r,\phi)=\frac12\left[\mathcal E(t)\pm\frac{e^{-i\phi}}{\sqrt r}\,
\mathcal E\!\left(\frac{t-\tau}{r}\right)\right],
\label{eq:E34}
\end{equation}
where the factor $r^{-1/2}$ ensures that the transformed copy carries the same energy as the
unmodified one, $(1/r)\int\dd t\,|\mathcal E((t-\tau)/r)|^{2}=A$. Expanding
$|\mathcal E_{3,4}(t,\tau,r,\phi)|^{2}$ and integrating over the whole pulse gives
Eq.~\eqref{eq:I34}, with the overlap of Eq.~\eqref{eq:SE}. Substituting Eq.~\eqref{eq:I34}
into Eq.~\eqref{eq:g2def}, the prefactors $A/2$ cancel, and the numerator and the
denominator become $\langle[1+X(\tau,r,\phi)][1-X(\tau,r,\phi)]\rangle_\phi$ and
$\langle1+X(\tau,r,\phi)\rangle_\phi\langle1-X(\tau,r,\phi)\rangle_\phi$, where
$X(\tau,r,\phi)=\Re[\SE(\tau,r)\,e^{-i\phi}]$ is the interference term. Expanding the
products gives Eq.~\eqref{eq:g2master}.

% =====================================================================
\section{Coherent-state input}
\label{app:coherent}
% =====================================================================

A continuous-mode coherent
state~\cite{blow_continuum_1990,combescure_coherent_2012,fabre_modes_2020} is defined as
\begin{equation}
\ket{[\alpha]}=\exp\!\left[\int\!\dd t\,\bigl(\alpha(t)\hat a^{\dagger}(t)
-\alpha^{*}(t)\hat a(t)\bigr)\right]\ket{0},
\label{eq:coherentdef}
\end{equation}
where the square brackets indicate a functional dependence on the square-integrable
amplitude $\alpha(t)$~\cite{roux_combining_2018}. Here $\hat a(t)$ annihilates a photon at time $t$,
with $[\hat a(t),\hat a^\dagger(t')]=\delta(t-t')$, and
$\bar n=\int\dd t\,|\alpha(t)|^{2}$ is the mean photon number. The state is an eigenstate of
$\hat a(t)$ for every $t$,
$\hat a(t)\ket{[\alpha]}=\alpha(t)\ket{[\alpha]}$.

The interferometer of Fig.~\ref{fig:setup-classical} is a passive linear network. The delay
and the scaling conserve the photon number and act
on every photon-number sector as transformations of the temporal mode, so they apply here
even though the canonical commutation relation of Eq.~\eqref{eq:ccr} holds only for a single
photon per mode. Passive linear networks map coherent states onto coherent states, with the
mode amplitudes transformed like classical
fields~\cite{combescure_coherent_2012,fabre_modes_2020}. The output is therefore a product
of coherent states in the two ports,
\begin{equation}
\ket{\Psi_{\rm out}}=\ket{[\alpha_3]}_3\otimes\ket{[\alpha_4]}_4,
\label{eq:outproduct}
\end{equation}
with the amplitudes $\alpha_{3,4}(t)$ obtained from Eq.~\eqref{eq:E34} by the substitution
$\mathcal E\to\alpha$.

By Eq.~\eqref{eq:outproduct}, the number of photons $n_k$ detected in port $k$ is Poisson
distributed with mean $\bar I_k=\int\dd t\,|\alpha_k(t)|^{2}$,
\begin{equation}
P(n_k)=e^{-\bar I_k}\frac{\bar I_k^{\,n_k}}{n_k!},
\label{eq:poisson}
\end{equation}
and the joint distribution factorizes, $P(n_3,n_4)=P(n_3)P(n_4)$. Two consequences
follow. First, the mean counts take the form of Eq.~\eqref{eq:I34} with $A\to\bar n$ and
$\SE(\tau,r)$ evaluated for $\mathcal E(t)=\alpha(t)$. Second, at fixed $\phi$ the two ports
are statistically independent, and
$\braket{n_3n_4}/(\braket{n_3}\braket{n_4})=1$ for all $\tau$, $r$ and $\phi$, the
counterpart of case~(i) of Sec.~\ref{sec:classical}, obtained here as a property of the
state rather than of a detector model.

When the relative phase is drawn from $P(\phi)$, the output is a mixture of the product
states of Eq.~\eqref{eq:outproduct}. The joint distribution
$\int\dd\phi\,P(\phi)P(n_3|\phi)P(n_4|\phi)$ is then correlated through $\phi$ alone, and
computing $\braket{n_3n_4}$ reproduces Eq.~\eqref{eq:g2master}. Cases (i)--(iii) of
Sec.~\ref{sec:classical} and the support condition therefore carry over unchanged. The
independence of the two ports at fixed phase does not depend on the detector, since each
detector acts on its own port: threshold detectors, which only record whether a port is
empty, also give uncorrelated clicks. With threshold detectors and a random phase, the
normalized coincidence rate no longer coincides with the $g^{(2)}(\tau,r)$ of
Eq.~\eqref{eq:g2master}, but a vanishing
coincidence rate still requires that one port be empty in every realization, \textit{i.e.}, that all
the light leave through a single port, which at $(\tau,r)=(0,1)$ again selects the binary
phase distributions of case~(iii).

% =====================================================================
\section{Estimation-theory background}
\label{app:estimation}
% =====================================================================

The standard definitions used in Sec.~\ref{sec:fisher} are collected here, following
Refs.~\cite{helstrom1976quantum,Liu_2020}. For a measurement with outcomes $y$ of
probability $p(y|\bm\theta)$, the Fisher information matrix is defined as
\begin{equation}
\Fc_{ij}=\mathbb E\!\left[
\left(\frac{\partial}{\partial\theta_i}\ln p(y|\bm\theta)\right)
\left(\frac{\partial}{\partial\theta_j}\ln p(y|\bm\theta)\right)\right].
\label{eq:FI-def}
\end{equation}
Its diagonal elements quantify the sensitivity of the outcome distribution to each
parameter, and a vanishing off-diagonal element means that, to leading order, the
uncertainty on one parameter does not degrade the estimate of the other. Optimizing over all
measurements replaces the logarithmic derivative $\partial_i\ln p$ by the symmetric
logarithmic derivative $\hat L_i$ of the state $\hat\rho$, defined implicitly by
\begin{equation}
\partial_i\hat\rho=\tfrac12\left(\hat\rho\hat L_i+\hat L_i\hat\rho\right),
\label{eq:lyapunov}
\end{equation}
and defines the quantum Fisher information matrix
\begin{equation}
\Fq_{ij}=\tfrac12\operatorname{Tr}\!\left(\hat\rho\{\hat L_i,\hat L_j\}\right).
\label{eq:qfi-def}
\end{equation}
For a pure state $\hat\rho=\ket{\psi}\bra{\psi}$, Eq.~\eqref{eq:qfi-def} reduces to
Eq.~\eqref{eq:qfi-pure}, whose second term removes the part of the motion of the state that
amounts to a global phase. Since $\Fc\preceq\Fq$, \textit{i.e.}, $\Fq-\Fc$ is positive semidefinite,
the Cram\'er--Rao inequalities of Sec.~\ref{sec:fisher} follow for an invertible $\Fc$, and
the inequality $(\Fc^{-1})_{ii}\ge1/\Fc_{ii}$ expresses that estimating several parameters
jointly cannot improve the precision on any one of them compared with the case in which the
others are known.

% =====================================================================
\section{Quantum Fisher information for photon pairs}
\label{app:qfi}
% =====================================================================

\subsection{Separable joint amplitude}
\label{app:qfi-sep}

Only the second photon depends on the parameters, so the QFIM of the state of
Eq.~\eqref{eq:psi} with $\JTA(t,t')=f(t)g(t')$ is that of the single-photon wave function
$\chi(t')=r^{-1/2}g\bigl((t'-\tau)/r\bigr)$. With $u=(t'-\tau)/r$, the derivatives of this
wave function read
\begin{equation}
\begin{gathered}
\partial_\tau\chi(t')=-r^{-3/2}\,\partial_ug(u),\\
\partial_r\chi(t')=-r^{-3/2}\bigl[\tfrac12g(u)+u\,\partial_ug(u)\bigr],
\end{gathered}
\label{eq:dtau-psi}
\end{equation}
and $\tau$ disappears from every inner product once $\dd t'=r\,\dd u$. With the integrals of
Eq.~\eqref{eq:moments-sep}, one finds $\braket{\chi|\partial_\tau\chi}=-J_4/r$ and
$\braket{\chi|\partial_r\chi}=-(J_3+\tfrac12)/r$, where $\Re J_3=-1/2$ by integration by
parts, together with $\braket{\partial_\tau\chi|\partial_\tau\chi}=J_1/r^{2}$,
$\braket{\partial_r\chi|\partial_r\chi}=(J_2-\tfrac14)/r^{2}$ and
$\braket{\partial_r\chi|\partial_\tau\chi}=(J_5+\tfrac12J_4)/r^{2}$. Inserting these into
Eq.~\eqref{eq:qfi-pure}, with $|J_3+\tfrac12|^{2}=|J_3|^{2}-\tfrac14$, gives
Eqs.~\eqref{eq:Ftt-sep}--\eqref{eq:Frt-sep}. The same inner products in
Eq.~\eqref{eq:uhlmann} give the mean Uhlmann curvature
$\Uc_{r\tau}=(4/r^{2})\Im(J_5-J_3^{*}J_4)$.

For the Gaussian amplitude of Eq.~\eqref{eq:gauss}, the integrals read
\begin{equation}
\begin{gathered}
J_1=\frac{1}{2\sigma^{2}}+\omega_0^{2},\quad
J_2=\frac34+\frac{\omega_0^{2}\sigma^{2}}{2},\\
J_3=-\frac12,\quad J_4=-i\omega_0,\quad J_5=0,
\end{gathered}
\label{eq:J-gauss}
\end{equation}
whence Eq.~\eqref{eq:gaussQFI} and $\Uc_{\tau r}=-\Uc_{r\tau}=2\omega_0/r^{2}$.

\subsection{Non-separable joint amplitude}
\label{app:qfi-ent}

For an entangled amplitude, the same steps give Eqs.~\eqref{eq:Ftt-sep}--\eqref{eq:Frt-sep}
with $J_n$ replaced by the double integrals $\tilde J_n$ of the joint temporal amplitude,
\begin{equation}
\begin{aligned}
\tilde J_1&=\!\iint\!\dd t\,\dd u\,|\partial_u\JTA(t,u)|^{2},\\
\tilde J_2&=\!\iint\!\dd t\,\dd u\,u^{2}|\partial_u\JTA(t,u)|^{2},\\
\tilde J_3&=\!\iint\!\dd t\,\dd u\,u\,\JTA^{*}(t,u)\,\partial_u\JTA(t,u),\\
\tilde J_4&=\!\iint\!\dd t\,\dd u\,\JTA^{*}(t,u)\,\partial_u\JTA(t,u),\\
\tilde J_5&=\!\iint\!\dd t\,\dd u\,u\,|\partial_u\JTA(t,u)|^{2}.
\end{aligned}
\label{eq:moments-ent}
\end{equation}
As before, the elements depend only on $r$, since the substitution $u=(t'-\tau)/r$ removes
$\tau$ from every $\tilde J_n$.

In the collective coordinates of Eq.~\eqref{eq:collective}, and for the Gaussian functions of
Eq.~\eqref{eq:phipm}, the integrals reduce to one-dimensional Gaussian moments and give
Eqs.~\eqref{eq:Ftt-ent}--\eqref{eq:Frr-ent}. The same moments give Eq.~\eqref{eq:split-ent}:
in these coordinates $\hat\omega_1\pm\hat\omega_2=\sqrt2\,\hat\omega_\pm$, the total dilation
is the sum of the dilations of the two collective modes, and the relative dilation is
$\hat t_+\hat\omega_-+\hat t_-\hat\omega_+$, whose variance follows from the independent
Gaussian moments of the $\pm$ modes. Equations~\eqref{eq:Ftt-ent}--\eqref{eq:Frr-ent}
and~\eqref{eq:split-ent} have been checked by direct numerical evaluation of
Eq.~\eqref{eq:qfi-pure} and of the HOM Fisher information on a two-dimensional grid.

% =====================================================================
\section{Fisher information of photon counting}
\label{app:fisher-counting}
% =====================================================================

This appendix derives, with the definitions of Appendix~\ref{app:estimation}, the FIM of the
two photon-counting measurements considered in Secs.~\ref{sec:fisher} and~\ref{sec:advantage}.

\subsection{Coincidence counting with photon pairs}
\label{app:fisher-cc}

Inserting the outcome probabilities of Eq.~\eqref{eq:clicks} into the FIM of
Eq.~\eqref{eq:FI-def}, which for a discrete outcome distribution $\{p_y\}$ reads
$\Fc_{ij}=\sum_y\partial_ip_y\,\partial_jp_y/p_y$, gives Eq.~\eqref{eq:CFI}; the no-click
outcome carries no information. For $\varepsilon=0$, the FIM reduces to
$\partial_i\SC(\tau,r)\,\partial_j\SC(\tau,r)/[1-\SC^{2}(\tau,r)]$, from which
Eq.~\eqref{eq:CFIlimit} follows in the limit $\SC(\tau,r)\to1$.

Consider now a single parameter $\theta$ imprinted as
$\ket{\psi(\theta)}=e^{-i\theta\hat G_2}\ket{\psi_0}$, where $\hat G_2$ is a Hermitian
operator acting on the photon in the second arm and $\hat G_1$ its counterpart on the first
arm. Since $\hat\Pi_{\rm swap}e^{-i\theta\hat G_2}=e^{-i\theta\hat G_1}\hat\Pi_{\rm swap}$, an
exchange-symmetric $\ket{\psi_0}$ gives
$\SC(\theta)=\braket{\psi_0|e^{-i\theta(\hat G_1-\hat G_2)}|\psi_0}$. The same symmetry gives
$\braket{\psi_0|\hat G_1-\hat G_2|\psi_0}=0$, which gives
$\SC(\theta)\simeq1-\theta^{2}\Var(\hat G_1-\hat G_2)/2$, and the lossless Fisher information
$[\partial_\theta\SC(\theta)]^{2}/[1-\SC^{2}(\theta)]$ tends, as $\theta\to0$, to
$\Var(\hat G_1-\hat G_2)$~\cite{descamps_time-frequency_2023,descamps_role_2026}, the result
used after Eq.~\eqref{eq:split}.

For a separable pair $\JTA(t,t')=f(t)g(t')$, the overlap of Eq.~\eqref{eq:SC-shear} reads
$\SC(\tau,r)=|\braket{f|\chi}|^{2}=\cos^{2}\alpha$, where $\ket{\chi}$ is the state of the scaled
and delayed photon, Appendix~\ref{app:qfi-sep}, and $\alpha$ is the Bures angle between
$\ket{f}$ and $\ket{\chi}$. Along any direction $\theta$ of the parameter plane, the state
$\ket{\chi}$ moves as $\partial_\theta\ket{\chi}=-i\hat G_\theta\ket{\chi}$, with the QFI
$\Fq_{\theta\theta}=4\Var(\hat G_\theta)$, the variance being taken in $\ket{\chi}$. The Bures
angle is the Fubini--Study distance between pure states, in which $\ket{\chi}$ moves at the speed
$[\Var(\hat G_\theta)]^{1/2}$, and the triangle inequality gives
$|\partial_\theta\alpha|\le[\Var(\hat G_\theta)]^{1/2}$. The lossless Fisher information of
coincidence counting then obeys
\begin{equation}
\begin{split}
\Fc_{\theta\theta}&=\frac{[\partial_\theta\SC(\tau,r)]^{2}}{1-\SC^{2}(\tau,r)}
=\frac{4\cos^{2}\alpha}{1+\cos^{2}\alpha}\,(\partial_\theta\alpha)^{2}\\
&\le2\Var(\hat G_\theta)=\frac{\Fq_{\theta\theta}}{2}
\end{split}
\label{eq:half-bound}
\end{equation}
at every operating point. Coincidence counting thus retrieves at most one half of the QFI of a
separable pair, a bound reached at the dip for identical photons, where $\alpha$ vanishes and
$|\partial_\theta\alpha|$ reaches $[\Var(\hat G_\theta)]^{1/2}$.

\subsection{Coherent states at fixed phase}
\label{app:coherent-fisher}

For a coherent input and a fixed relative phase $\phi$, the photon counts in the two output
ports are independent Poisson variables of means $\bar I_3$ and $\bar I_4$,
Eq.~\eqref{eq:poisson}. Let $\partial_i$ denote differentiation with respect to $\tau$ or $r$
at fixed $\phi$. For $\bar I_3,\bar I_4>0$, the score
$\partial_i\ln p=\sum_{k}(n_k-\bar I_k)\,\partial_i\bar I_k/\bar I_k$ is a sum of independent
terms of zero mean, and the expectation of the product of the scores gives the FIM
\begin{equation}
\Fc_{ij}=\frac{\partial_i\bar I_3\,\partial_j\bar I_3}{\bar I_3}
+\frac{\partial_i\bar I_4\,\partial_j\bar I_4}{\bar I_4}.
\label{eq:FIpoisson}
\end{equation}
Writing $\bar I_{3,4}=\bar n[1\pm m(\tau,r,\phi)]/2$ with
$m(\tau,r,\phi)=\Re[\SE(\tau,r)e^{-i\phi}]$, Eq.~\eqref{eq:FIpoisson} becomes
Eq.~\eqref{eq:FIclassical}. At an exactly dark port, the expression is singular, and the
Fisher information reported there is the limit obtained by approaching the operating point
along the parameter direction under consideration, with $\phi$ held fixed.

% =====================================================================
\section{Classical benchmark}
\label{app:classical-bound}
% =====================================================================

Throughout, a classical field of mean photon number $\bar n$ in the temporal mode $g(t)$ is
split on a balanced beam splitter, which gives a coherent amplitude $\alpha_0 g(t)$ in each
arm, with $|\alpha_0|^{2}=\bar n/2$. In the transformed arm, the amplitude becomes
$\alpha_0 v_\theta(t)$, where $v_\theta(t)=\braket{t|v_\theta}$ is the temporal mode of the
single-photon state
\begin{equation}
\ket{v_\theta}=e^{-i\theta\hat G_2}\ket{g}
\label{eq:vtheta}
\end{equation}
obtained by applying the delay, with generator $\hat G_2=\hat\omega_2$, or the
scaling, with generator $\hat G_2=\hat K_2$ of Eq.~\eqref{eq:dilgen}. The state of the other
arm does not depend on $\theta$. Single-photon means such as $\braket{\hat G_2}$ and
$\Var(\hat G_2)$ are taken in the single-photon state of mode $g(t)$; for
$g(t)=a(t)e^{-i\omega_0t}$ with a real envelope $a(t)$, $\braket{\hat\omega_2}=\omega_0$ and
$\braket{\hat K_2}=\omega_0\braket{\hat t_2}$.

% ---------------------------------------------------------------------
\subsection{Quantum Fisher information of classical light}
\label{app:qfi-classical}
% ---------------------------------------------------------------------

\emph{Stabilized phase.} With a stabilized relative phase, the state of the two arms is the
pure product $\ket{[\alpha_0 g]}\otimes\ket{[\alpha_0 v_\theta]}$, and its QFI is that of the
transformed arm. The overlap of two coherent states of amplitudes $\alpha_0 u(t)$ and
$\alpha_0 v(t)$ is
\begin{equation}
\braket{[\alpha_0 u]|[\alpha_0 v]}=\exp\Bigl(-\tfrac12|\alpha_0|^{2}\|u-v\|^{2}
+i|\alpha_0|^{2}\Im\braket{u|v}\Bigr),
\label{eq:coh-overlap}
\end{equation}
and their fidelity is
$|\braket{[\alpha_0 u]|[\alpha_0 v]}|^{2}=\exp(-|\alpha_0|^{2}\|u-v\|^{2})$.
For neighboring values of the parameter, Eq.~\eqref{eq:vtheta} gives
$\ket{v_{\theta+\dd\theta}}-\ket{v_\theta}=-i\,\dd\theta\,\hat G_2\ket{v_\theta}+O(\dd\theta^{2})$,
and $\|v_{\theta+\dd\theta}-v_\theta\|^{2}=\braket{\hat G_2^{2}}\dd\theta^{2}$. For pure states,
the fidelity and the QFI are related by
$|\braket{\psi_\theta|\psi_{\theta+\dd\theta}}|^{2}=1-\Fq\,\dd\theta^{2}/4+O(\dd\theta^{3})$,
which gives
\begin{equation}
\Fq=4|\alpha_0|^{2}\braket{\hat G_2^{2}}=2\bar n\braket{\hat G_2^{2}},
\label{eq:qfi-coh-stab}
\end{equation}
\textit{i.e.}, $2\braket{\hat G_2^{2}}$ per photon. The mean of the generator contributes
because the coherent state carries an optical phase relative to the reference arm, which a
phase-sensitive measurement detects: a generator with a nonzero mean shifts this phase by
$\braket{\hat G_2}\dd\theta$. For a photon pair, which has a fixed number of photons, the same
shift is a global phase of the two-photon state, which is not observable, and only
$\Var(\hat G_2)$ contributes to the QFI per photon, $4\Var(\hat G_2)/2$. The excess of
Eq.~\eqref{eq:qfi-coh-stab} per photon over the separable pair is therefore the carrier term
$2\braket{\hat G_2}^{2}$.

\emph{Random phase.} With a uniformly random relative phase, the state of the transformed
arm is the phase average of the coherent state,
\begin{equation}
\begin{split}
\rho_\theta&=\int_0^{2\pi}\!\frac{\dd\varphi}{2\pi}\,
\ket{[\alpha_0 e^{i\varphi}v_\theta]}\bra{[\alpha_0 e^{i\varphi}v_\theta]}\\
&=\sum_{n=0}^{\infty}p_n\ket{n_{v_\theta}}\bra{n_{v_\theta}},
\end{split}
\label{eq:rho-random}
\end{equation}
with the Poisson weights $p_n=e^{-|\alpha_0|^{2}}|\alpha_0|^{2n}/n!$, where
$\ket{n_{v}}=(\hat a_v^{\dagger})^{n}\ket{0}/\sqrt{n!}$ contains $n$ photons in the mode
$v(t)$. The second equality follows from expanding the coherent state on Fock states of the
mode $v_\theta(t)$: the phase average cancels all coherences between different photon
numbers. The transformation conserves the photon number: the states
$\ket{n_{v_\theta}}$ with different $n$ remain in orthogonal subspaces for all $\theta$, while
the weights $p_n$ do not depend on $\theta$. The symmetric logarithmic derivative of
$\rho_\theta$ is then block diagonal in the photon number, and the QFI of the mixture is the
weighted average of the QFIs of its components,
\begin{equation}
\Fq[\rho_\theta]=\sum_{n}p_n\,\Fq\bigl[\ket{n_{v_\theta}}\bigr].
\label{eq:qfi-mixture}
\end{equation}
In $\ket{n_v}$, the $n$ photons occupy the same mode without correlation, and the generator
acts as the sum $\sum_{k=1}^{n}\hat G_2^{(k)}$ of the single-photon generators. The variance
of this sum is $n\Var(\hat G_2)$, which gives $\Fq[\ket{n_{v_\theta}}]=4n\Var(\hat G_2)$. Averaging
over $n$ gives
\begin{equation}
\Fq[\rho_\theta]=4|\alpha_0|^{2}\Var(\hat G_2)=2\bar n\Var(\hat G_2),
\label{eq:qfi-coh-random}
\end{equation}
\textit{i.e.}, $2\Var(\hat G_2)$ per photon, the QFI per photon of a separable pair. Phase
randomization removes the carrier term of Eq.~\eqref{eq:qfi-coh-stab}, since a phase shift of
the mode is then indistinguishable from the random phase. Any classical state with a uniformly
random relative phase is a mixture of the states of Eq.~\eqref{eq:rho-random} with distributed
$|\alpha_0|^{2}$, and, by convexity of the QFI, its QFI per photon cannot exceed
$2\Var(\hat G_2)$.

% ---------------------------------------------------------------------
\subsection{Photon counting with a random phase}
\label{app:counting-random}
% ---------------------------------------------------------------------

For a coherent input of mean photon number $\bar n$ and a uniform relative phase $\phi$, the
output ports 3 and 4 hold, at fixed $\phi$, independent coherent states with the mean photon
numbers $\bar I_{3,4}=\bar n[1\pm s(\tau,r)\cos\phi]/2$ of Sec.~\ref{sec:adv-random}. The
counts $n_3$ and $n_4$ are then independent Poisson variables at fixed $\phi$. Their sum
$n=n_3+n_4$ is Poissonian with
mean $\bar n$ whatever $\phi$, and, conditioned on $n$ and $\phi$, each of the $n$ detected
photons exits through port~3 with probability $p_\phi=(1+s\cos\phi)/2$, independently of the
others, as a classical particle at a beam splitter of transmission $p_\phi$. The count $n_3$ is
therefore binomial at fixed $\phi$. Since $\phi$ is common to all photons of a shot, the
binomial distribution is averaged over $\phi$ as a whole, not photon by photon, which gives
\begin{equation}
P_n(k|s)=\binom{n}{k}\bigl\langle p_\phi^{k}(1-p_\phi)^{n-k}\bigr\rangle_\phi ,
\label{eq:Pnk}
\end{equation}
where $\braket{\cdot}_\phi$ denotes the average over the uniform phase. The joint distribution
of the counts factorizes as $P(n_3,n)=\bar p_n\,P_n(n_3|s)$, with
$\bar p_n=e^{-\bar n}\bar n^{n}/n!$ independent of the parameters. The logarithmic derivative
acts on $P_n(n_3|s)$ only, and the Fisher information is the average over $n$, given by
Eq.~\eqref{eq:Jns}, of the information factors
\begin{equation}
F_n(s)=\sum_{k=0}^{n}\frac{[\partial_sP_n(k|s)]^{2}}{P_n(k|s)} .
\label{eq:IN}
\end{equation}
The FIM on $(\tau,r)$ follows by the chain rule, Eq.~\eqref{eq:FIcoh}.

Events with $n\le1$ carry no information, since a single photon exits through either port
with probability $\braket{p_\phi}_\phi=1/2$. For $n=2$, the coincidence probability is
$P_2(1|s)=2\braket{p_\phi(1-p_\phi)}_\phi=\tfrac12(1-s^{2}/2)$, \textit{i.e.}, a dip of visibility
$1/2$, and $P_2(0|s)=P_2(2|s)=\tfrac14(1+s^{2}/2)$, which gives the factor
$F_2(s)=s^{2}/(1-s^{4}/4)$ of Sec.~\ref{sec:adv-random}. For larger $n$, the average in
Eq.~\eqref{eq:Pnk} is that of a polynomial of degree $n$ in
$x=\cos\phi$ with the weight $1/(\pi\sqrt{1-x^{2}})$, and is computed exactly by
Gauss--Chebyshev quadrature with $\lfloor n/2\rfloor+1$ nodes. The factor
$\bar F(\bar n,s)$ of Eq.~\eqref{eq:Jns} is evaluated with photon-number cut-offs well beyond
the optimum of Eq.~\eqref{eq:Qcl}, and has been checked against a direct summation over
$(n_3,n_4)$; the code is provided as Supplemental Material.

% ---------------------------------------------------------------------
\subsection{Bound for every classical state}
\label{app:bound}
% ---------------------------------------------------------------------

Any classical state of the mode $g(t)$ has a non-negative Glauber--Sudarshan function,
\begin{equation}
\hat\rho=\int\!\dd^{2}\alpha\,P(\alpha)\,\ket{[\alpha g]}\bra{[\alpha g]},\qquad
P(\alpha)\ge0,
\label{eq:Pfunction}
\end{equation}
and is a statistical mixture of coherent states. Averaging over the relative phase maps each
coherent component onto a phase-randomized one, whose counting statistics are those of
Appendix~\ref{app:counting-random} with mean photon number $|\alpha|^{2}$. The outcome
distribution of $\hat\rho$ is therefore the mixture
$P(k)=\int\dd^{2}\alpha\,P(\alpha)\,P_\alpha(k)$ of these distributions. The Fisher
information of a fixed measurement is jointly convex in the outcome distribution and its
derivative, since $(x,y)\mapsto y^{2}/x$ is jointly convex for $x>0$: mixing distributions can
only blur their dependence on the parameters, and the information of a mixture never exceeds
the weighted average of the Fisher information of its components. For each component,
the definition of Eq.~\eqref{eq:Qcl} gives
$\bar F(|\alpha|^{2},s)\le Q_{\rm cl}(s)\,|\alpha|^{2}$, which gives
\begin{equation}
\begin{split}
\Fc_{ij}[\hat\rho]&\le\int\!\dd^{2}\alpha\,P(\alpha)\,\bar F(|\alpha|^{2},s)\,
\partial_is\,\partial_js\\
&\le Q_{\rm cl}(s)\,\partial_is\,\partial_js\int\!\dd^{2}\alpha\,P(\alpha)|\alpha|^{2},
\end{split}
\label{eq:bound-derivation}
\end{equation}
where the last integral is the mean photon number $\bar n$. This is Eq.~\eqref{eq:Cs}.

\bibliographystyle{apsrev4-2}
\bibliography{MyLibrary}

\end{document}